\documentclass{aa}     
\usepackage{caption}

\usepackage{txfonts}
\usepackage{graphicx}
\usepackage{subfigure}
\usepackage{placeins}
\usepackage{url}
\usepackage[dvipsnames]{xcolor}
                                
\begin{document}

   \title{Optical spectropolarimetry of two $\gamma$-ray-emitting narrow-line Seyfert 1 galaxies: a probe of broad-line region geometry}

   \titlerunning{BLR Geometry of $\gamma$-NLSy1 Galaxies}
   \authorrunning{B. Rajput et al.}

   \author{Bhoomika Rajput \inst{1}
            \and
          Walter Max-Moerbeck\inst{1}
          \and
          Roberto J. Assef\inst{2}
          \and
          Paolo Goldoni \inst{3}
          \and
          C. S. Stalin \inst{4}
          }
   \institute{Departamento de Astronom{\'i}a, Universidad de Chile, Camino El Observatorio 1515, Las Condes, Santiago, Chile\\
   \email{bhoomikarjpt2@gmail.com}
   \and Instituto de Estudios Astrof\'isicos, Facultad de Ingenier\'ia y Ciencias, Universidad Diego Portales, Av. Ej\'ercito Libertador 441, Santiago, Chile
   \and Universit\'{e} Paris Cit\'{e}, CNRS, CEA, Astroparticule et Cosmologie, F-75013 Paris, France
   \and Indian Institute of Astrophysics, Block II, Koramangala, Bangalore 560034, Karnataka, India
}

   \date{Received / Accepted}
\abstract
{The detection of $\gamma$-ray emission from narrow-line Seyfert~1 (NLSy1) galaxies by the \textit{Fermi} Gamma-ray Space Telescope has established these sources as a new class of $\gamma$-ray-emitting active galactic nuclei (AGNs). Unlike blazars and radio galaxies, which host massive black holes ($10^{8}$--$10^{10}\,M_{\odot}$) in elliptical galaxies, NLSy1 systems contain lower-mass black holes ($10^{6}$--$10^{8}\,M_{\odot}$) and are likely associated with different host environments. This challenges the conventional picture of relativistic jet formation and suggests a broader diversity among $\gamma$-ray-emitting AGNs.}
{We investigate the spectropolarimetric properties of the BLR in two $\gamma$-ray-emitting NLSy1 galaxies, FBQS~J1644+2619 and TXS~2116$-$077, with the aim of assessing whether polarization signatures can be used to probe BLR geometry and kinematics and provide independent constraints on black hole masses.}
{We obtained multi-epoch optical spectropolarimetric observations between April and August 2024 with FORS2 mounted on the ESO Very Large Telescope (VLT). The data were reduced using the standard ESO pipeline within the \texttt{esorex} environment. From the extracted ordinary and extraordinary beams, we derived the Stokes parameters, polarization degree, and polarization position angle (PA) as functions of wavelength. We focused on the broad H$\alpha$ emission-line region and compared its polarization properties with those of the adjacent continuum. The analysis included measurements of polarized broad-line profiles, comparisons of the line widths in direct and polarized light, and an assessment of wavelength-dependent polarization variations across the emission-line region.}
{Polarized broad H$\alpha$ emission is detected in both sources at significance levels exceeding $4\sigma$, with continuum-corrected polarization degrees of $(0.220\pm0.049)\%$ for FBQS~J1644+2619 and $(0.365\pm0.090)\%$ for TXS~2116$-$077. In FBQS~J1644+2619, the broad H$\alpha$ FWHM is comparable in total and polarized flux, measuring $1423\pm33$ km s$^{-1}$ and $1520^{+466}_{-329}$ km s$^{-1}$, respectively, yielding statistically consistent black-hole mass estimates of $\log(M_{\rm BH}/M_\odot)=7.06^{+0.09}_{-0.10}$ and $7.12^{+0.25}_{-0.24}$. In contrast, TXS~2116$-$077 exhibits substantially broader polarized H$\alpha$ emission, with the FWHM increasing from $2165\pm71$ km s$^{-1}$ in total flux to $5374^{+2163}_{-1607}$ km s$^{-1}$ in polarized flux, corresponding to black-hole mass estimates of $\log(M_{\rm BH}/M_\odot)=7.26^{+0.09}_{-0.09}$ and $8.07^{+0.32}_{-0.33}$, respectively. We observe apparent PA rotations of approximately $60^{\circ}$ in FBQS~J1644+2619 and $16^{\circ}$ in TXS~2116$-$077 across the H$\alpha$ profile, accompanied by structure in the $q$--$u$ plane. These features are qualitatively reminiscent of polarization signatures predicted by equatorial-scattering models. Our results highlight the diversity of polarized broad-line properties in \(\gamma\)-ray-emitting NLS1 galaxies and demonstrate the potential of spectropolarimetry to provide complementary insights into their BLR kinematics and scattering environments.
}
   {}

   \maketitle
   

\section{Introduction}
Narrow-line Seyfert 1 (NLSy1) galaxies constitute a peculiar subclass of active galactic nuclei (AGNs), characterized by relatively low black hole masses ($10^{6}$--$10^{8},M_{\odot}$), high accretion rates, and distinctive optical emission-line properties \citep{1985ApJ...297..166O, 1989ApJ...342..224G, 2002ApJ...565...78B, 2004ApJ...606L..41G, 2008RMxAC..32...86K, 2017ApJS..229...39R}. Their defining spectroscopic characteristics include relatively narrow permitted emission lines, with the full width at half-maximum (FWHM) of H$\beta$ being less than $2000~\mathrm{km\,s^{-1}}$, relatively weak $\mathrm{[O\,\text{\small III}]}$ $\lambda5007$ emission ($\mathrm{[O\,\text{\small III}]}$/H$\beta < 3$), and strong optical $\mathrm{Fe\,\text{\small II}}$ multiplets \citep{1985ApJ...297..166O, 1989ApJ...342..224G}. The prominent $\mathrm{Fe\,\text{\small II}}$ emission and narrow Balmer lines place NLSy1 galaxies at one extreme of the Eigenvector~1 parameter space, commonly interpreted as a consequence of high Eddington-ratio accretion and dense broad-line region (BLR) gas \citep{1992ApJS...80..109B, 2008RMxAC..32...86K, 2017ApJS..229...39R}.

NLSy1 galaxies are among the most rapidly variable AGN in the X-ray band and frequently exhibit a pronounced soft X-ray excess, indicating strong accretion activity in the innermost regions surrounding the supermassive black hole \citep{1996A&A...305...53B, 1999ApJS..125..297L, 2012MNRAS.420.1848D}. Their estimated Eddington ratios are often close to or above unity, suggesting that they are systems experiencing rapid black hole growth \citep{1992ApJS...80..109B, 2004ApJ...606L..41G}. Consequently, NLSy1 galaxies have traditionally been regarded as young AGN evolving toward more massive systems \citep{2004ApJ...606L..41G, 2008RMxAC..32...86K}. Because they are predominantly hosted by spiral galaxies and were historically classified as radio-quiet objects, they were not expected to launch powerful relativistic jets \citep{1995PASP..107..803U, 2008RMxAC..32...86K}.

This picture changed dramatically with the discovery of radio-loud and $\gamma$-ray-emitting NLSy1 galaxies (hereafter $\gamma$-NLSy1s) by the \textit{Fermi} Large Area Telescope \citep{2009ApJ...699..976A, 2009ApJ...707L.142A}. These detections established NLSy1 galaxies as a new class of $\gamma$-ray-emitting AGN and demonstrated that powerful relativistic jets can also develop in systems hosting comparatively low-mass black holes \citep{2009ApJ...707L.142A, 2012AIPC.1505..574F}. The broadband properties of $\gamma$-NLSy1 galaxies closely resemble those of blazars, exhibiting strong radio emission, compact relativistic jets on parsec scales, superluminal motion, rapid variability across the electromagnetic spectrum, and double-peaked spectral energy distributions (SEDs) extending from radio wavelengths to GeV $\gamma$-rays \citep{2012MNRAS.426..317D,2015A&A...575A..13F}. Their high-energy emission is commonly interpreted within leptonic scenarios, where relativistic electrons upscatter either synchrotron photons produced within the jet or external photon fields associated with the accretion disk, BLR, and dusty torus through the inverse-Compton process \citep{1993ApJ...416..458D,1994ApJ...421..153S}. The resulting SEDs are frequently Compton dominated and often resemble those of flat-spectrum radio quasars (FSRQs), despite the significantly lower black hole masses and predominantly disk-galaxy hosts inferred for NLSy1 systems \citep{2009ApJ...707L.142A,2019ApJ...872..169P,2020Univ....6..136F}.

Understanding the geometry and kinematics of the BLR in $\gamma$-NLSy1 galaxies is essential for determining whether these systems are simply low-mass analogues of blazars or represent a distinct stage of AGN evolution. Optical spectropolarimetry provides a unique tool for probing otherwise unresolved regions of AGN through the polarization properties of both continuum and emission-line radiation. In particular, velocity-resolved polarization across broad emission lines can reveal the structure of the BLR and the location of scattering regions \citep{1985ApJ...297..621A, 2004MNRAS.350..140S, 2005MNRAS.359..846S}. Equatorial scattering models predict characteristic rotations of the polarization position angle across broad emission lines and ordered excursions in the Stokes $q-u$ plane, whereas polar scattering generally produces simpler polarization signatures with little velocity-dependent structure \citep{2004MNRAS.350..140S, 2005MNRAS.359..846S}.

Although spectropolarimetric studies of NLSy1 galaxies remain relatively scarce \citep[e.g.][]{1989ApJ...342..224G, 1999ApJ...518..219K, 2023AandA...678A..63S, 2024MNRAS.532.3187J}, they offer a promising avenue for investigating the relationship between the jet, BLR, and scattering regions. A particularly notable result was obtained for the $\gamma$-NLSy1 galaxy PKS~2004$-$447, where the broad H$\alpha$ line observed in polarized flux was found to be substantially broader than in direct light,
suggesting that spectropolarimetry may provide complementary constraints on the BLR velocity field and black-hole mass estimates, potentially helping to assess the effects of orientation \citep{2016MNRAS.458L..69B}. Such measurements are especially important for jet-dominated AGN, where projection effects may lead to systematic underestimates of virial black hole masses.

In this work, we present optical spectropolarimetric observations of two $\gamma$-ray-emitting NLSy1 galaxies: FBQS~J1644+2619 ($z=0.145$; \citealt{2015MNRAS.452..520D}), located at R.A.$=16^{\rm h}44^{\rm m}42.53^{\rm s}$ and Dec.$=+26^\circ19'13.23''$ (J2000), and TXS~2116$-$077 ($z=0.260$; \citealt{2018ApJ...853L...2P,2018MNRAS.477.5127Y}), located at R.A.$=21^{\rm h}18^{\rm m}52.96^{\rm s}$ and Dec.$=-07^\circ32'27.59''$ (J2000). Using optical spectropolarimetric observations obtained with FOcal Reducer and low dispersion Spectrograph~2 (FORS2) on the Very Large Telescope (VLT), we investigate the polarization properties of the broad H$\alpha$ emission line and the surrounding continuum. Our primary goal is to determine the origin of the observed polarization and explore whether the polarization signatures can provide constraints on the geometry and kinematics of the BLR in $\gamma$-ray-emitting NLSy1 galaxies.

The remainder of this paper is organized as follows. Section~\ref{sec:observations} describes the observations, data reduction, and polarimetric calibration. The analysis methods are presented in Section~\ref{sec:analysis}. The results and their discussion are given in Section~\ref{sec:results}, and the main conclusions are summarized in Section~\ref{sec:summary}.

\section{Observations and data reduction}\label{sec:observations}
\subsection{Observations}
Optical spectropolarimetric observations of FBQS~J1644+2619 and TXS~2116$-$077 were obtained between April and August 2024 using the FORS2 mounted on Unit Telescope~1 (Antu) of the European Southern Observatory's VLT. The observations were carried out in spectropolarimetric (PMOS) mode using the 300I grism together with the OG590 order-sorting filter, providing spectral coverage over approximately 6000--11000 \AA, including the H$\alpha$ emission line and the adjacent continuum region for both sources.

A $0.7\arcsec$ slit was employed, with half-wave plate (HWP) positions of $0^\circ$, $22.5^\circ$, $45^\circ$, and $67.5^\circ$. An exposure time of 660 s was used at each HWP position, resulting in a total integration time of 2640 s for a complete polarimetric cycle. 

Multiple observing blocks (OBs) were obtained to improve the signal-to-noise ratio of the final spectra and to assess the consistency of the polarimetric measurements across different observing epochs. FBQS~J1644+2619 was observed in six OBs between April and August 2024, whereas TXS~2116$-$077 was observed in nine OBs between July and August 2024. Details of the individual OBs are provided in Table~A.1. For FBQS~J1644+2619, the seeing ranged from $\sim0.45\arcsec$ to $0.78\arcsec$, with airmasses between $\sim1.59$ and $1.78$. For TXS~2116$-$077, the corresponding seeing ranged from $\sim0.53\arcsec$ to $0.81\arcsec$, with airmasses between $\sim1.06$ and $1.38$.

\subsection{Data reduction}
The data were reduced using the ESO FORS2 pipeline within the \texttt{esorex} environment, following standard dual-beam spectropolarimetric procedures \citep{1996aspo.book.....T,2006PASP..118..146P}. Bias subtraction, flat-fielding, wavelength calibration, and spectral extraction were performed following the standard PMOS procedure. For each OB, the spectra corresponding to the four HWP orientations were reduced independently. One-dimensional spectra of the ordinary and extraordinary beams were extracted using identical extraction apertures to minimize systematic differences between the two polarized components. Wavelength calibration was performed using arc-lamp exposures acquired during the same observing run. No dedicated cosmic-ray rejection was applied.

The extracted spectra were interpolated onto a common wavelength grid, and the normalized Stokes parameters, $q$ and $u$ were calculated from the relative intensities of the ordinary and extraordinary beams at the four HWP orientations, following the standard dual-beam spectropolarimetric formalism \citep{1996aspo.book.....T,2006PASP..118..146P}. The Stokes intensity spectrum, $I$, was obtained from the combined ordinary and extraordinary beam intensities. The resulting Stokes spectra form the basis of the polarization analysis described in the following section. The main reduction settings and wavelength-calibration statistics are summarized in Table~A.2.

The FORS2 longitudinal atmospheric dispersion corrector (LADC) was used throughout the observations. Its target separation was fixed at 1072~mm for FBQS~J1644+2619 and varied from $\sim$370 to 1070~mm for TXS~2116$-$077.

\subsection{Polarimetric calibration}\label{subsec:pol}
Polarimetric calibration was assessed using polarized and unpolarized standard stars observed throughout the observing campaign. The polarized standard Hiltner~652 was used to verify the polarization degree and position-angle calibration, while the unpolarized standards HD~10038, HD~42078, and WD~1620$-$391 were used to estimate the residual instrumental polarization. The measured polarization properties of these standards are presented in Table~\ref{tab:Stand_stars}. For Hiltner~652, we measured a polarization degree of $P=(5.814\pm0.008)\%$ and a position angle of $PA=(179.91\pm0.04)^\circ$. These values are consistent with the R- and I-band measurements reported by \citet{2017MNRAS.464.4146C}, who obtained $P=(6.218\pm0.004)\%$ and $PA=(179.39\pm0.03)^\circ$ in the R band, and $P=(5.613\pm0.004)\%$ and $PA=(179.46\pm0.03)^\circ$ in the I band. The unpolarized standards show low polarization levels ($P\sim0.1\%$), consistent with previous FORS2 measurements \citep{2017MNRAS.464.4146C}, indicating a low level of residual instrumental polarization.

The instrumental polarization offsets were estimated from the combined spectra of the unpolarized standard-star observations. The spectra were combined and rebinned using inverse-variance weighting, and the mean Stokes parameters were calculated over the selected wavelength range after excluding spectral bins deviating by more than four standard deviations from the distribution of the measurements. For FBQS~J1644+2619, the resulting offsets, estimated from HD~42078 and HD~10038, are $q_{\rm inst}=0.0204\pm0.0041\%$ and $u_{\rm inst}=-0.0065\pm0.0041\%$. For TXS~2116$-$077, the corresponding offsets, estimated from HD~10038 and WD~1620$-$391, are $q_{\rm inst}=0.0512\pm0.0048\%$ and $u_{\rm inst}=-0.0203\pm0.0047\%$. These offsets were applied to the Stokes parameters of the respective science observations. The polarization position-angle zero point was calibrated independently using Hiltner~652.

\begin{table*}[]
\caption{Details of the observed standard stars}\label{tab:Stand_stars}
    \centering
    \begin{tabular}{lccccccccc} \hline
    Standard star & Type & RA & Dec & q$_{\rm mean}$ & u$_{\rm mean}$ & P & $\chi$   \\
        & & (J2000) & (J2000) & (\%) & ($\%$) & (\%) & ($^\circ$) \\ \hline
    Hiltner~652 & Polarized & 17 43 19.59 & -28 40 32.76 & 5.814$\pm$0.008 & -0.017$\pm$0.008 & 5.814$\pm$0.008$^{*}$ & 179.91$\pm$0.04$^{*}$   \\ 
    HD~42078 & Unpolarized & 06 06 41.04 & -42 17 55.69 & 0.017$\pm$0.006 & 0.047$\pm$0.006 & 0.049$\pm$0.006 & 35.27$\pm$3.43 \\
    HD~10038 & Unpolarized & 01 37 18.59 & -40 10 38.46 & 0.025$\pm$0.006 & -0.055$\pm$0.006 & 0.061$\pm$0.006 & 147.30$\pm$2.73 \\
    WD~1620$-$391 & Unpolarized & 16 23 33.84 & -39 13 46.16 & 0.097$\pm$0.008 & 0.049$\pm$0.008 & 0.108$\pm$0.008 & 13.41$\pm$2.20 \\ \hline
    \end{tabular}
\tablefoot{The asterisk values of P and $\chi$ reported for the polarized standard star Hiltner~652 correspond to the weighted mean of the observations obtained on 2024 July 07 and 2024 August 08. For the unpolarized standard stars, the listed values are based on single observations: HD~42078 was observed on 2024 April 01, HD~10038 on 2024 July 30, and WD~1620$-$391 on 2024 August 29.}    
\end{table*}

\section{Data analysis}\label{sec:analysis}

The normalized Stokes spectra obtained from the individual OBs were used to investigate the continuum and emission-line polarization properties of both sources. Before combining the observations, the consistency of the individual OB measurements was assessed to identify possible variations in their polarization properties. The science Stokes spectra were corrected for residual instrumental polarization and the polarization position-angle zero point, as described in Subsection~\ref{subsec:pol}. Galactic interstellar polarization (ISP) was also corrected using the Planck thermal-dust polarization maps. The procedures adopted for these corrections and the subsequent analysis are described in the following subsections.

\subsection{Galactic interstellar polarization}
\label{app:isp}

Galactic ISP was estimated using the Planck 353-GHz GNILC thermal-dust polarization map (\url{COM_CompMap_IQU-thermaldust-gnilc-varres_2048_R3.00.fits}; \citealt{2020A&A...641A...4P}), which has a HEALPix resolution of $N_{\rm side}=2048$. The Stokes $I$, $Q$, and $U$ parameters were extracted at the source positions, and the sub-mm polarization fraction and position angle were calculated. The Planck Stokes parameters were converted to the IAU convention by reversing the sign of \(U\) \citep{2016A&A...594A...1P}. The polarization angle of thermal dust emission was then rotated by \(90^\circ\) to obtain the optical extinction polarization direction, and the polarization angle was transformed from the Galactic to the equatorial reference frame. The sub-mm polarization was converted to optical ISP using the relation $P_V=p_{353}\tau_V/R_{\rm S/V}$, where $\tau_V=A_V/1.086$, $A_V=R_V E(B-V)$, $p_{353}=P_{353}/I_{353}$ and the adopted conversion ratio was $R_{\rm S/V}=4.2$ \citep{2015A&A...576A.106P}. The wavelength dependence of the ISP was modeled using the Serkowski law \citep{1975ApJ...196..261S}, adopting $\lambda_{\max}=5500$~\AA\ and $K=1.15$.

The uncertainties in the ISP estimates were obtained by propagating the uncertainties in the adopted sub-mm-to-optical conversion ratio, $R_{\rm S/V}=4.2$, combining its statistical and systematic uncertainties (0.2 and 0.3, respectively) in quadrature. The resulting uncertainty, $\sigma_{R_{\rm S/V}}=0.36$, was propagated to the ISP degree and fractional Stokes parameters, while the ISP position angle was kept fixed. The uncertainties in the Planck GNILC Stokes measurements were also incorporated into the error propagation. This uncertainty budget does not include uncertainties in Galactic reddening or the adopted Serkowski-law parameters.

For FBQS~J1644+2619, the derived ISP degree is 
$P_{\rm ISP}=0.2150\pm0.0238\%$ at 5500~\AA\ and 
$0.1922\pm0.0213\%$ at the observed H$\alpha$ wavelength 
(7514.41~\AA). The corresponding fractional Stokes parameters 
at 5500~\AA\ are $q_{\rm ISP}=-0.2085\pm0.0236\%$ and 
$u_{\rm ISP}=-0.0526\pm0.0116\%$, while at H$\alpha$ they are 
$q_{\rm ISP}=-0.1864\pm0.0211\%$ and 
$u_{\rm ISP}=-0.0471\pm0.0104\%$, with an ISP position angle 
of $97.08^\circ$. For TXS~2116$-$077, the ISP degree is 
$0.2138\pm0.0281\%$ at 5500~\AA\ and 
$0.1766\pm0.0232\%$ at the observed H$\alpha$ wavelength 
(8269.13~\AA), with $q_{\rm ISP}=-0.0785\pm0.0164\%$ and 
$u_{\rm ISP}=-0.1988\pm0.0296\%$ at 5500~\AA, and 
$q_{\rm ISP}=-0.0648\pm0.0136\%$ and 
$u_{\rm ISP}=-0.1643\pm0.0245\%$ at H$\alpha$. The ISP 
position angle is $124.24^\circ$. These estimates are below 
the empirical Serkowski upper limits of $9E(B-V)$, which are 
$0.639\%$ and $1.656\%$ for FBQS~J1644+2619 and 
TXS~2116$-$077, respectively.

The ISP correction was applied directly to the observed Stokes parameters in Stokes space, thereby accounting for the Galactic foreground polarization through vector subtraction rather than scalar subtraction of polarization degrees. The ISP-corrected Stokes parameters were subsequently used in the continuum and H$\alpha$ polarization analysis.

\subsection{Telluric absorption and spectral masking}
\label{app:telluric}

Regions affected by telluric absorption and residual atmospheric or sky features were masked at the original spectral sampling before rebinning. The masking was performed separately for the two sources, accounting for their different redshifts and observed H$\alpha$ wavelengths.

For FBQS~J1644+2619, the masked wavelength intervals were 7590--7640\,\AA\ and 8520--8580\,\AA, corresponding to atmospheric absorption and residual instrumental features, respectively.

For TXS~2116$-$077, the strongly H$_2$O-affected intervals identified using a SkyCalc atmospheric transmission model were masked. These intervals were 8180.0--8185.5, 8190.5--8196.5, 8198.5--8201.5, 8228.5--8237.5, 8244.5--8247.5, 8257.5--8260.5, 8275.5--8278.5, 8282.5--8285.5, 8288.5--8291.5, 8305.5--8308.5, 8322.5--8325.5, and 8340.5--8343.5\,\AA. Additional atmospheric or residual sky regions at 7275--7335, 7580--7630, 7780--7830, and 8550--8620\,\AA\ were also excluded.

The broad polarized H$\alpha$ component of TXS~2116$-$077 remains clearly present after applying these masks, including the wavelength regions contributing to its broad wings. This indicates that the measured polarized H$\alpha$ profile is not produced by individual telluric-contaminated pixels.

\subsection{Combination and rebinning of the Stokes spectra}

After applying the instrumental and Galactic ISP corrections, the normalized Stokes parameters from the individual OBs were combined using inverse-variance weighting to improve the signal-to-noise ratio of the final spectropolarimetric data products. We also analyzed the individual OB measurements to investigate changes in polarization properties over the course of the observing campaign.

To further improve the signal-to-noise ratio, the combined Stokes spectra were rebinned along the wavelength axis before calculating the polarization properties. Owing to the different signal-to-noise ratios of the two datasets, bin sizes of 25 pixels for FBQS~J1644+2619 and 35 pixels for TXS~2116$-$077 were adopted. Several bin sizes were explored, and the adopted values were found to provide stable polarization measurements while retaining the spectral structure across the broad H$\alpha$ emission line.

\subsection{Polarization measurements}

The degree of linear polarization and polarization position angle were calculated from the normalized Stokes parameters as

\begin{equation}
P=\sqrt{q^2+u^2},
\end{equation}

\begin{equation}
\chi=\frac{1}{2}\arctan\left(\frac{u}{q}\right),
\end{equation}

The polarization position angle, $\chi$, was calculated with the appropriate quadrant correction following \citet{2009PASP..121..993B}. The polarization degree was corrected for statistical bias following the prescription of \citet{1974ApJ...194..249W} (see also \citealt{1985A&A...142..100S}), and the corresponding uncertainties were propagated from those of the normalized Stokes parameters. For measurements with $P/\sigma_P>4$, the debiasing correction is small compared with the measurement uncertainties.

To characterize the continuum and emission-line polarization properties, we followed the standard spectropolarimetric methodology commonly adopted for Seyfert galaxies and, more recently, NLSy1 galaxies (e.g., \citealt{2002MNRAS.335..773S,2005MNRAS.359..846S,2023AandA...678A..63S}). Mean Stokes parameters were measured over the wavelength range 6200--8800\,\AA, excluding the noisier spectral edges. The continuum polarization was estimated using two line-free continuum windows located on either side of the H$\alpha$ emission complex. Each continuum window spans approximately 200\,\AA\ and is separated from the line center by at least 300\,\AA\ to minimize contamination from the broad-line wings.

\subsection{Continuum subtraction and H$\alpha$ polarization}
\label{app:line_polarization}

The polarization associated with the broad H$\alpha$ emission was determined after removing the continuum contribution directly in Stokes space. A linear continuum model was fitted to the total-flux spectrum using the continuum windows and interpolated across the emission-line region. The continuum-corrected Stokes parameters were then calculated as

\begin{equation}
q_{\rm line} =
\frac{q_{\rm obs} I_{\rm obs} - q_{\rm cont} I_{\rm cont}}
{I_{\rm line}},
\end{equation}

\begin{equation}
u_{\rm line} =
\frac{u_{\rm obs} I_{\rm obs} - u_{\rm cont} I_{\rm cont}}
{I_{\rm line}},
\end{equation}

where $I_{\rm obs}$ is the observed total flux, $I_{\rm cont}$ is the continuum model, and $I_{\rm line}=I_{\rm obs}-I_{\rm cont}$ represents the continuum-subtracted line flux. The polarization degree and position angle of the emission-line region were subsequently derived from the continuum-corrected Stokes parameters. This approach accounts for the vector nature of polarization and allows the intrinsic polarization properties of the H$\alpha$ emission to be investigated independently of the underlying continuum.

\subsection{Polarization variability and combined measurements}
\label{app:ob_variability}

Before combining the individual observations, we examined the consistency of the polarization measurements across the OBs. The measurements obtained for each OB are presented in Tables \ref{Tab:OB_FBQS} and \ref{tab:txs_polarization_seeing}. For FBQS~J1644+2619, the H$\alpha$ Stokes parameters exhibit statistically significant variations between OBs, with $\chi^2=19.63$ and 66.18 for $q$ and $u$, respectively, for 5 degrees of freedom ($p=0.0015$ and $p<10^{-4}$). The joint $q+u$ test yields $\chi^2=85.81$ for 10 degrees of freedom ($p<10^{-4}$), indicating that the line-polarization vector is not consistent with a single constant value throughout the observing campaign.

For TXS~2116$-$077, the corresponding tests give $\chi^2=16.64$ for $q$ and 0.86 for $u$, each for 8 degrees of freedom ($p=0.034$ and $p=0.999$), while the joint $q+u$ test gives $\chi^2=17.50$ for 16 degrees of freedom ($p=0.354$). Although the individual $q$ measurements show some OB-to-OB variation, the line-polarization vector as a whole is statistically consistent with a common value throughout the observing campaign.

The inverse-variance-combined spectra are therefore interpreted as representing the average polarized properties over each observing campaign, while the individual OB measurements are retained to document the observed variations. Changes in seeing, slit losses, and host-galaxy dilution may contribute to the observed differences, and we therefore do not uniquely attribute them to intrinsic variability.

\begin{figure*}
\hspace{-0.1cm}
\includegraphics[width=18truecm,height=11.0truecm]{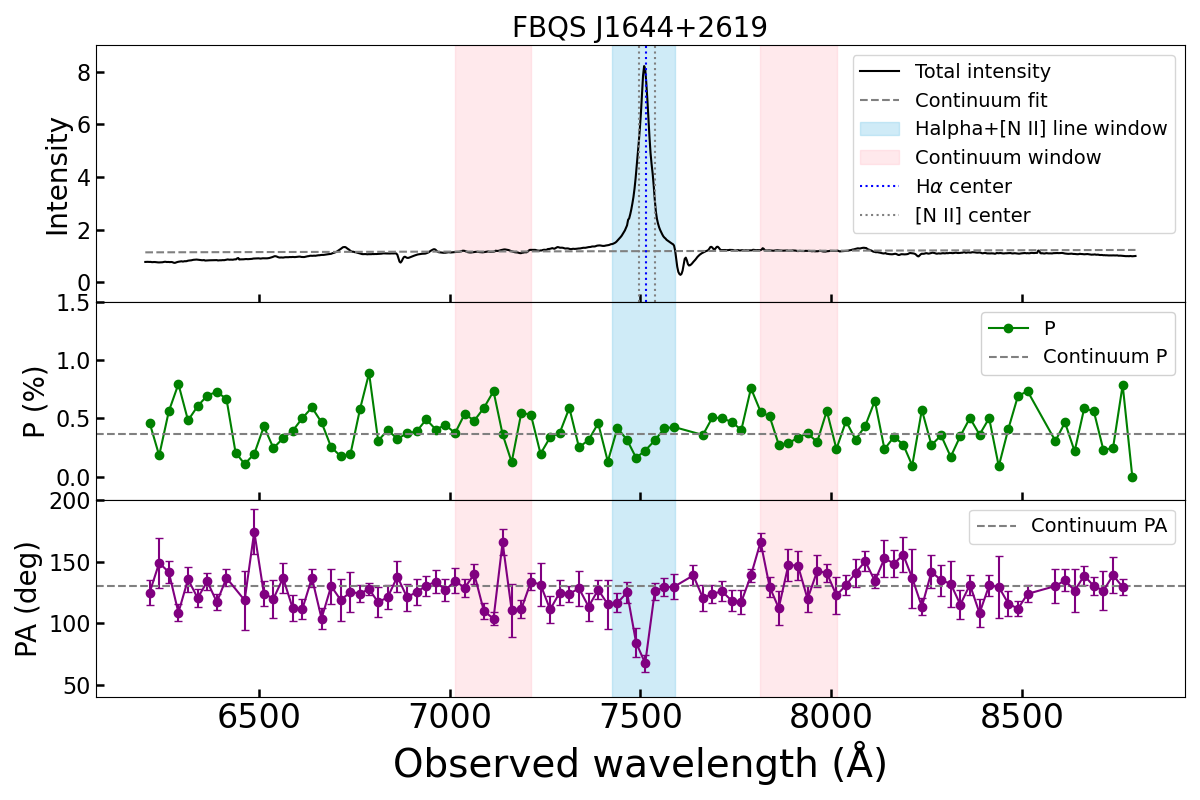}
\caption{Spectropolarimetric properties of FBQS~J1644+2619. From top to bottom: total-flux spectrum, polarization degree, and polarization position angle as a function of observed wavelength. The skyblue shaded region indicates the H$\alpha$+$\mathrm{[N\,\text{\small II}]}$ emission-line window, while the pink shaded regions mark the continuum windows used to estimate the continuum polarization. The dashed horizontal lines indicate the continuum polarization and polarization position angle.
}
\label{fig:FBQS_Pol_properties}     
\end{figure*}

\begin{figure*}
\hspace{-0.1cm}
\includegraphics[width=18truecm,height=11.0truecm]{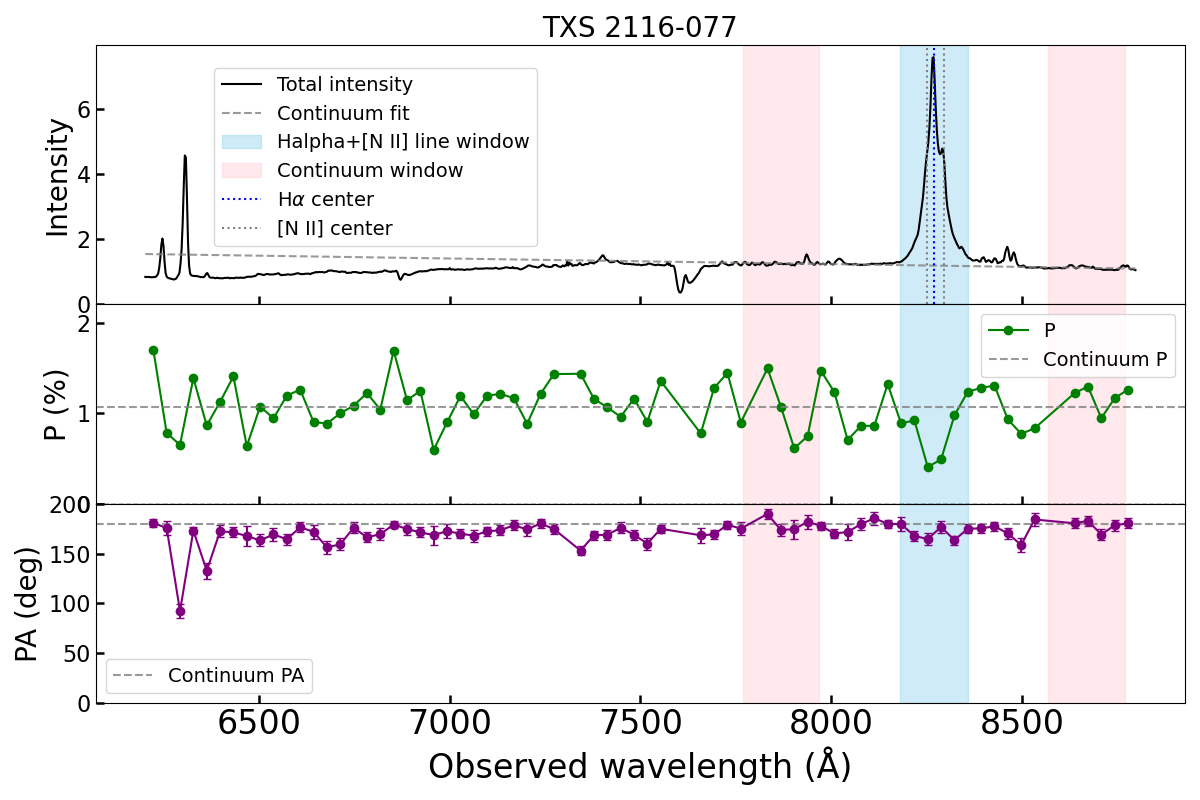}
\caption{Spectropolarimetric properties of TXS~2116$-$077. The details are identical to those presented in Figure
\ref{fig:FBQS_Pol_properties}.}
\label{fig:TXS_Pol_properties}
\end{figure*}

The polarization properties derived from the combined spectra, including the mean, continuum, and continuum-subtracted H$\alpha$ polarization degrees and position angles, are summarized in Table~\ref{tab:polarization}. Figures~\ref{fig:FBQS_Pol_properties} and \ref{fig:TXS_Pol_properties} present the total-flux spectra together with the normalized Stokes parameters $q$ and $u$, the degree of linear polarization, and the polarization position angle for FBQS~J1644+2619 and TXS~2116$-$077, respectively.

\begin{table*}[t!]
\centering
\caption{Individual observing-block (OB) polarization measurements for FBQS J1644+2619. $P_{\rm cont}$ and $\mathrm{PA}_{\rm cont}$ denote the continuum polarization degree and position angle, while $P_{\rm H\alpha}$ and $\mathrm{PA}_{\rm H\alpha}$ denote the continuum-subtracted H$\alpha$ polarization.}\label{Tab:OB_FBQS}
\label{tab:fbqs_polarization_seeing}
\begin{tabular}{lcccccccccc}
\hline
OB & Seeing (") & Airmass & $P_{\rm cont}$ (\%) & $\sigma_{P,\rm cont}$ (\%) & $\mathrm{PA}_{\rm cont}$ ($^\circ$) & $\sigma_{\mathrm{PA,cont}}$ ($^\circ$) & $P_{\rm H\alpha}$ (\%) & $\sigma_{P,\rm H\alpha}$ (\%) & $\mathrm{PA}_{\rm H\alpha}$ ($^\circ$) & $\sigma_{\mathrm{PA,H\alpha}}$ ($^\circ$) \\
\hline
OB1        & 0.45 & 1.59 & 0.1757 & 0.0794 & 125.53 & 11.80 & 0.9877 & 0.1062 &  60.72 &  3.06 \\
OB2        & 0.78 & 1.63 & 0.1690 & 0.0987 & 146.21 & 14.46 & 0.1491 & 0.1266 & 117.35 & 18.54 \\
OB3        & 0.49 & 1.78 & 0.4515 & 0.0759 &  92.58 &  4.75 & 0.2048 & 0.1014 &  79.04 & 12.71 \\
OB4 & 0.70 & 1.69 & 0.5069 & 0.0999 & 124.57 &  5.57 & 0.0853 & 0.1267 &  63.49 & 23.77 \\
OB5 & 0.73 & 1.59 & 0.6680 & 0.0774 & 129.94 &  3.30 & 0.0874 & 0.1106 & 175.87 & 22.48 \\
OB6        & 0.75 & 1.65 & 0.7617 & 0.0921 & 141.96 &  3.44 & 0.3584 & 0.1235 & 121.56 &  9.33 \\
\hline
\end{tabular}
\end{table*}

\begin{table*}[t!]
\centering
\caption{Individual observing block (OB) polarization measurements for TXS~2116$-$077. $P_{\rm cont}$ and $\mathrm{PA}_{\rm cont}$ denote the continuum polarization degree and position angle, while $P_{\rm H\alpha}$ and $\mathrm{PA}_{\rm H\alpha}$ denote the continuum-subtracted H$\alpha$ polarization. The $P_{\rm H\alpha}=0$ values are consistent with non-detections given their $1\sigma$ uncertainties.}
\label{tab:txs_polarization_seeing}

\begin{tabular}{lcccccccccc}
\hline
OB & Seeing (") & Airmass & $P_{\rm cont}$ (\%) & $\sigma_{P,\rm cont}$ (\%) & $\mathrm{PA}_{\rm cont}$ ($^\circ$) & $\sigma_{\mathrm{PA,cont}}$ ($^\circ$) & $P_{\rm H\alpha}$ (\%) & $\sigma_{P,\rm H\alpha}$ (\%) & $\mathrm{PA}_{\rm H\alpha}$ ($^\circ$) & $\sigma_{\mathrm{PA,H\alpha}}$ ($^\circ$) \\
\hline
OB1        & 0.62 & 1.16 & 1.5948 & 0.1619 & 153.44 &  2.89 & 0.3485 & 0.1912 & 160.47 & 13.78 \\
OB2 & 0.71 & 1.08 & 0.5328 & 0.1957 & 155.49 &  9.88 & 0.8403 & 0.2054 & 163.76 &  6.80 \\
OB3 & 0.70 & 1.14 & 0.3983 & 0.1768 &   0.47 & 11.62 & 0.3921 & 0.1973 & 156.08 & 12.88 \\
OB4        & 0.75 & 1.38 & 0.8868 & 0.2450 &  10.82 &  7.63 & 0.4884 & 0.2312 & 117.27 & 12.26 \\
OB5        & 0.76 & 1.07 & 1.0537 & 0.1956 &   5.53 &  5.23 & 0.2689 & 0.2077 & 147.15 & 17.51 \\
OB6        & 0.81 & 1.06 & 2.2315 & 0.1891 & 174.93 &  2.42 & 0.4086 & 0.2155 & 154.05 & 13.36 \\
OB7 &0.72 & 1.15 & 0.9527 & 0.2863 &  49.77 &  8.24 & 0.8257 & 0.5789 &  98.11 & 16.45 \\
OB8 & 0.68 & 1.34 & 2.0383 & 0.2699 &   0.98 &  3.76 & 0.0000 & 0.5987 & 166.88 & 30.57 \\
OB9        & 0.53 & 1.28 & 2.1041 & 0.1662 &  21.55 &  2.26 & 0.2933 & 0.1781 & 148.78 & 14.88 \\
\hline
\end{tabular}
\end{table*}

\begin{table*}
\centering
\caption{Measured polarization properties of the two $\gamma$-ray NLSy1 galaxies. The quoted uncertainties correspond to $1\sigma$ confidence intervals.}
\label{tab:polarization}
\begin{tabular}{lcccccc}
\hline
Source & $P_{\rm mean}$ (\%) & $\chi_{\rm mean}$ ($^\circ$) & $P_{\rm cont}$ (\%) & $\chi_{\rm cont}$ ($^\circ$) & $P_{\rm H\alpha}$ (\%) & $\chi_{\rm H\alpha}$ ($^\circ$)\\ \hline
FBQS~J1644+2619 & 0.391$\pm$0.015 & 127.60$\pm$1.09 & 0.366$\pm$0.035 & 130.14$\pm$2.73 & $0.220\pm0.049$ & 73.23$\pm$6.20 \\
TXS~2116$-$077 & 1.032$\pm$0.026 & 172.91$\pm$0.71 & 1.062$\pm$0.076 & 179.67$\pm$2.04 & $0.365\pm0.090$ & 154.74$\pm$6.89 \\
\hline
\end{tabular}
\end{table*}

\subsection{H$\alpha$ profile decomposition}\label{profile_decom}

The total-flux H$\alpha$ emission-line profile was modeled after subtraction of the local continuum. The continuum baseline was estimated from line-free spectral regions on either side of the H$\alpha$+$\mathrm{[N\,II]}$ complex using a linear polynomial. The continuum-subtracted profile was then decomposed into broad and narrow H$\alpha$ components and the $\mathrm{[N\,II]}$~$\lambda\lambda6548,6583$ doublet.

\begin{figure*}
\hspace{-0.7cm}
\begin{subfigure}{}
    \includegraphics[width=10truecm,height=8.0truecm]{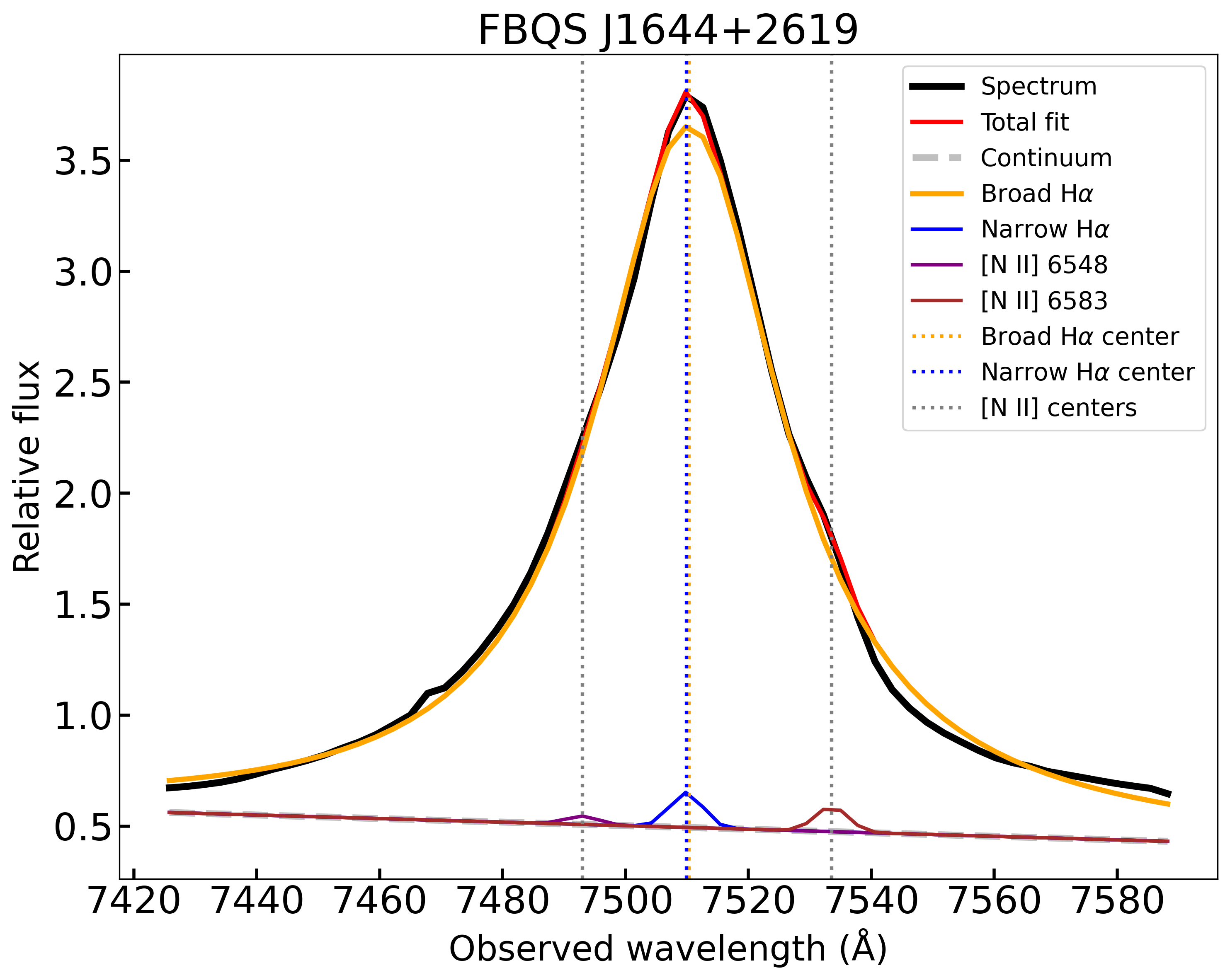}
    \includegraphics[width=10truecm,height=8.0truecm]{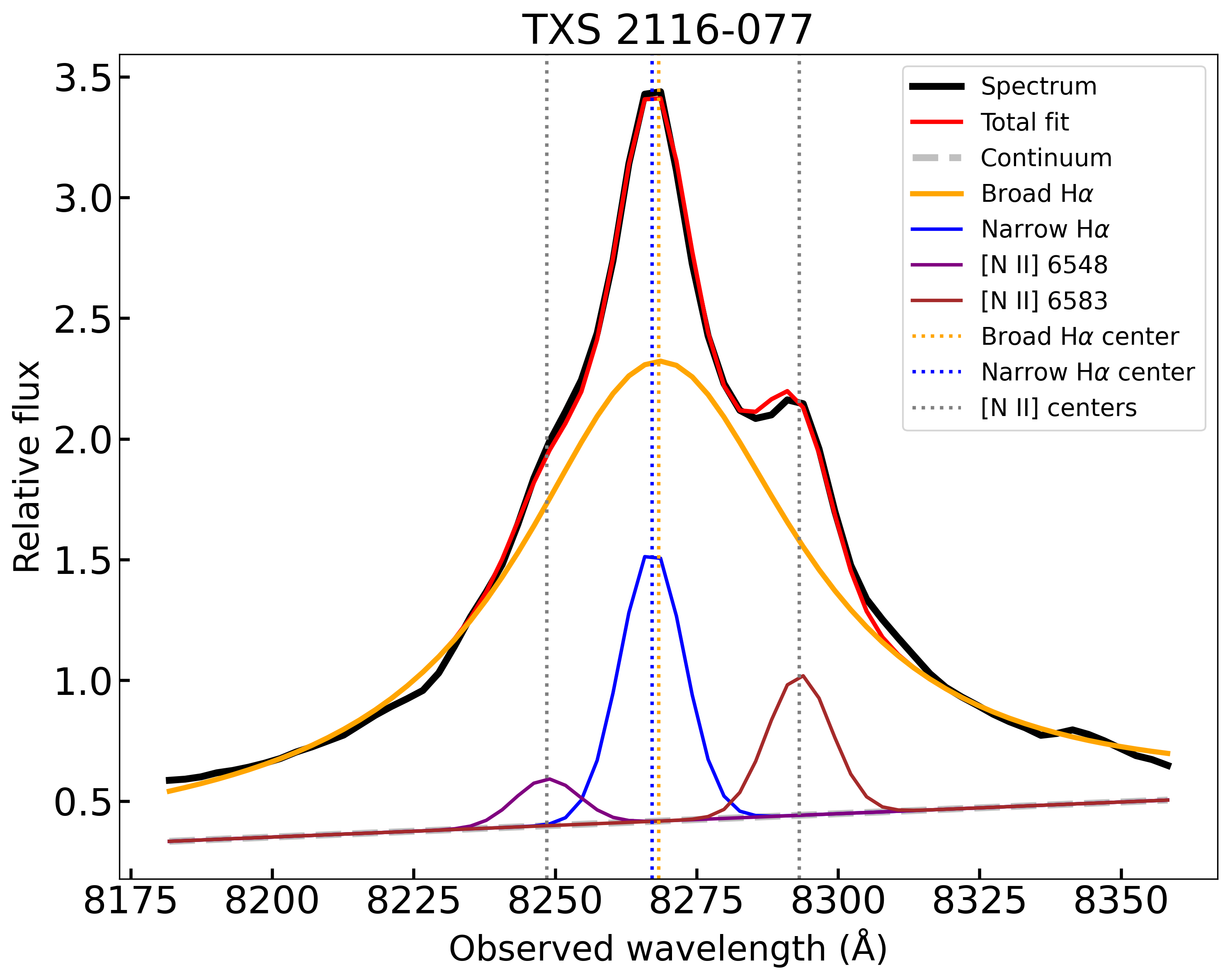}
\end{subfigure}      
\caption{The direct-light H$\alpha$ and $\mathrm{[N\,\text{\small II}]}$ complex spectra for both sources. The black lines display the continuum-subtracted total-flux data, while the colored curves illustrate the respective broad, narrow, and doublet fitting model decompositions used to determine the rest-frame FWHM metrics.}
\label{fig:direct_spec}
\end{figure*}

Following \citet{2001A&A...372..730V}, the broad H$\alpha$ component was modeled with a Lorentzian profile, while the narrow H$\alpha$ and $\mathrm{[N\,II]}$ emission lines were represented by Gaussian functions. The wavelength separation of the $\mathrm{[N\,II]}$ doublet was fixed to the laboratory values, and the theoretical intensity ratio $I(6583)/I(6548)=2.96$ was adopted \citep{2000MNRAS.312..813S}. The centroid and width of the broad H$\alpha$ component were allowed to vary freely during the fitting procedure. The measured FWHM was corrected for the instrumental resolution of FORS2 (9.6\,\AA) to obtain the intrinsic broad-line width. The best-fitting models are shown in Figure~\ref{fig:direct_spec}.

\begin{figure*}
\hspace{-0.7cm}
\begin{subfigure}{}
    \includegraphics[width=10truecm,height=8.0truecm]{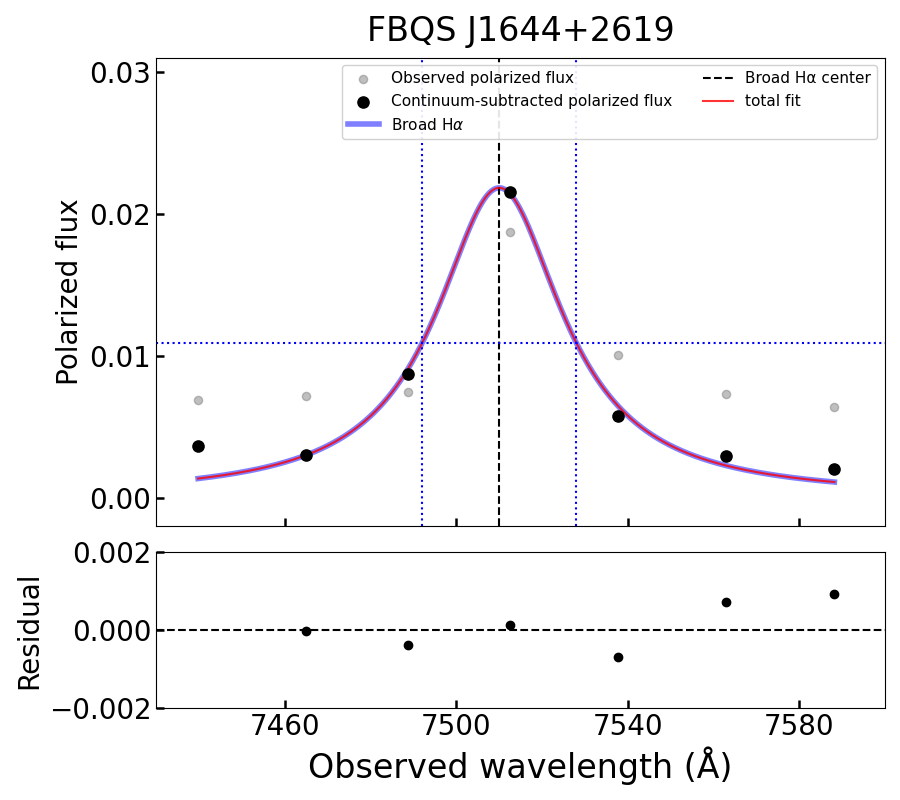}
    \includegraphics[width=10truecm,height=8.0truecm]{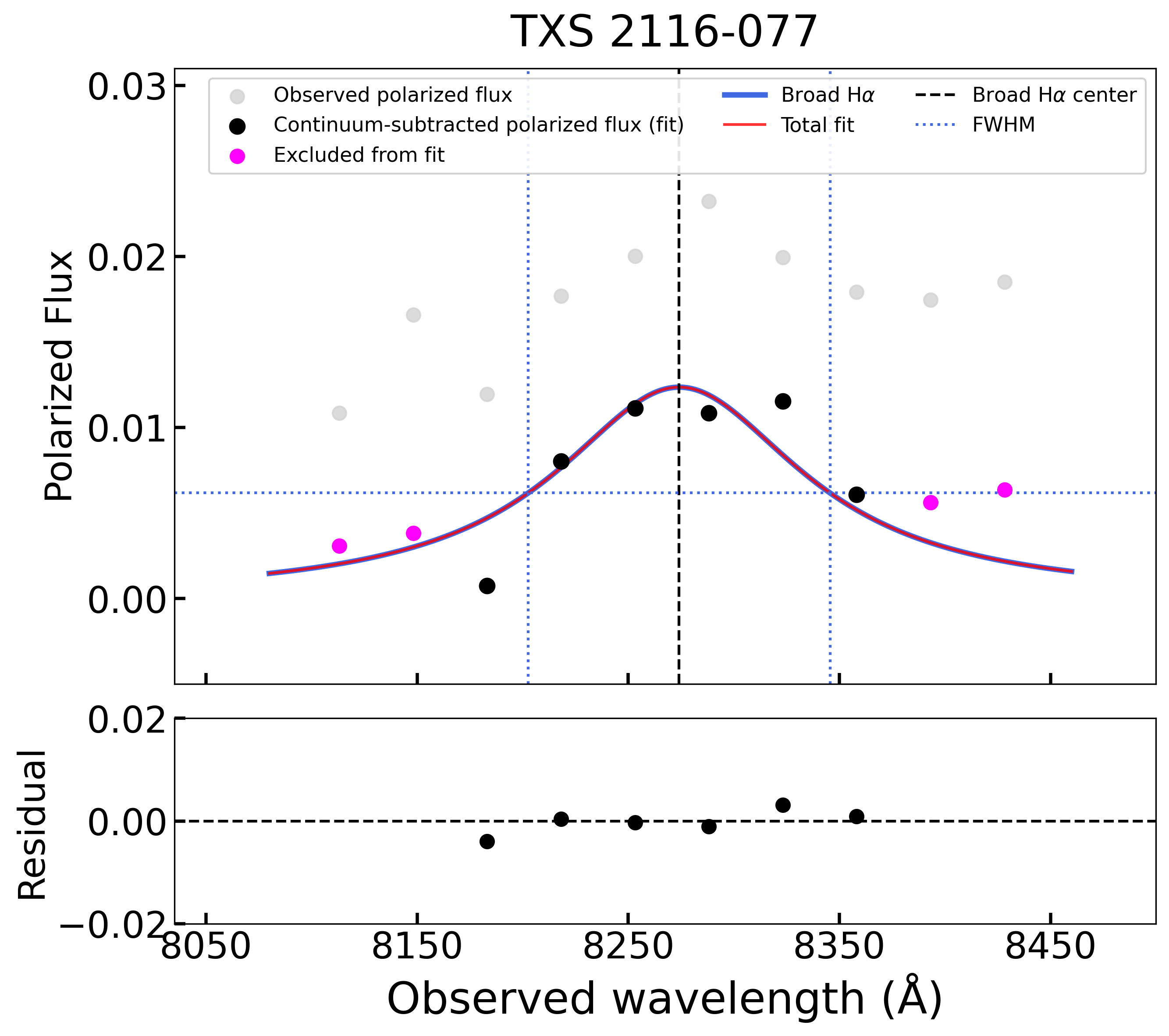}
\end{subfigure}      
 \caption{Polarized-flux spectra and corresponding model decompositions of the H$\alpha$--$\mathrm{[N\,\text{\small II}]}$ complex for both sources. The grey and black points represent the observed and continuum-subtracted polarized fluxes, respectively. In each panel, the vertical black dashed line indicates the redshifted H$\alpha$ line center, while the blue dotted lines mark the half-maximum flux level and the corresponding FWHM boundaries. In the right panel (TXS~2116$-$077), the magenta points are excluded from the fit and are shown only to illustrate the extended wings of the polarized H$\alpha$ profile.} 
\label{fig:polarized_spec}
\end{figure*}

\begin{figure*}
\hspace{-0.2cm}
\begin{subfigure}{}
    \includegraphics[width=9truecm,height=6.5truecm]{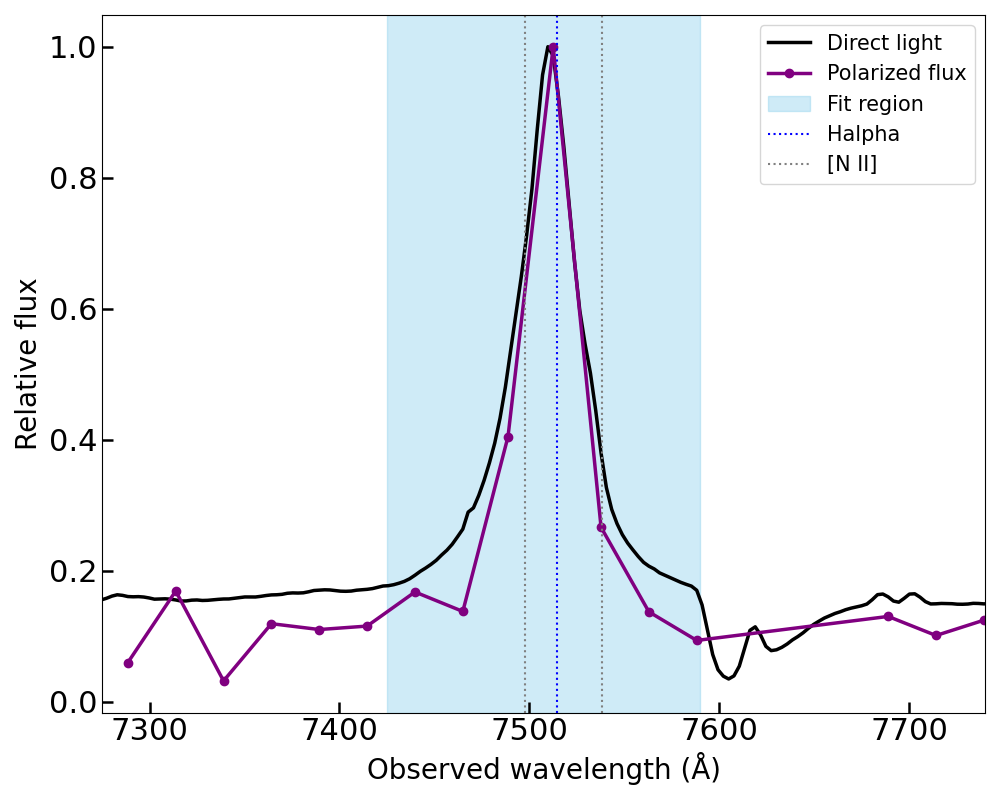}
    \includegraphics[width=9truecm,height=6.5truecm]{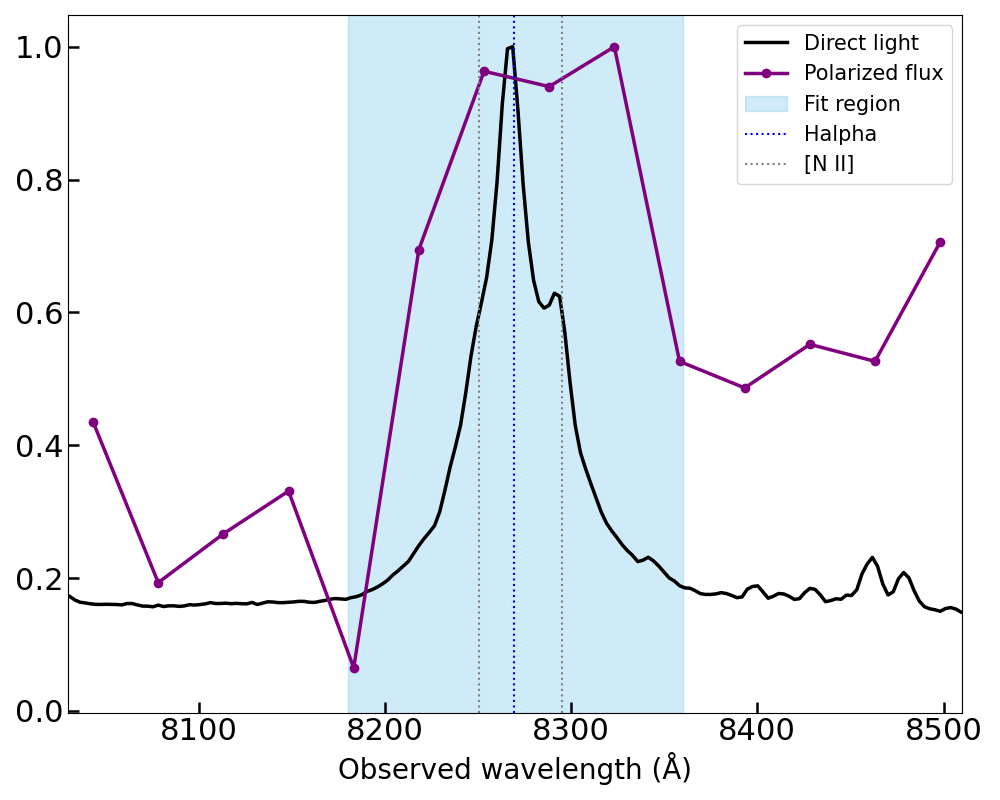}
\end{subfigure}      
\caption{Comparison of the direct-light and polarized-flux H$\alpha$ line profiles for both sources.}
\label{fig:direct_pol_spec}
\end{figure*}

The polarized H$\alpha$ profile was fitted using a similar approach after subtraction of the local polarized continuum. The broad H$\alpha$ component was modeled with a Lorentzian profile, while narrow H$\alpha$ was excluded because no significant polarized narrow-line emission was detected. The polarized spectra and their best-fitting models are shown in Figure~\ref{fig:polarized_spec}. A direct comparison of the total-flux and polarized H$\alpha$ profiles is also shown in Figure~\ref{fig:direct_pol_spec}.

For TXS~2116$-$077, the polarized broad H$\alpha$ profile is constrained by only six valid binned data points, limiting the robustness of the fitted line width. We therefore examined the sensitivity of the measured FWHM to the adopted fitting procedure, including alternative profile shapes, fitting windows, binning, and masking choices. The alternative profile models yield larger FWHM values, with the two-Gaussian and Gauss--Hermite (GH4) models giving values in the range of approximately 6694--6902 km\,s$^{-1}$, indicating that the inferred line width depends on the assumed profile shape. However, some alternative fits do not provide reliable uncertainty estimates because of convergence difficulties. Furthermore, extending the fitting window does not increase the number of valid data points available to constrain the profile. These tests highlight the limitations in determining the polarized-line width robustly. We therefore consider the apparent broadening of the polarized H$\alpha$ profile in TXS~2116$-$077 to be tentative, given the limited number of data points.

\subsection{Black-hole mass estimation}
\label{app:bhmass}

The FWHM of the broad H$\alpha$ component was measured from both the total-flux and polarized-flux spectra. The observed line widths were converted to rest-frame velocities and used to estimate black-hole masses following the empirical H$\alpha$-based calibrations of \citet{2005ApJ...630..122G,2007ApJ...670...92G}. The rest-frame FWHM of the broad H$\alpha$ emission line was adopted as the virial velocity width.

The H$\alpha$ luminosity was first estimated from the monochromatic continuum luminosity at 5100\,\AA\ using

\begin{equation}
L_{\mathrm{H}\alpha}
=
(5.25\pm0.02)\times10^{42}
\left(
\frac{L_{5100}}{10^{44}\ {\rm erg\ s^{-1}}}
\right)^{1.157\pm0.005}
{\rm erg\ s^{-1}},
\end{equation}

where $L_{5100}$ is the monochromatic continuum luminosity at 5100\,\AA. To account for the intrinsic scatter in the \(L_{5100}\)–\(L_{\mathrm{H}\alpha}\) relation, we adopted a value of 0.078 dex, as reported by \cite{2015ApJ...806..109J}, for the \cite{2005ApJ...630..122G} relation over its calibrated luminosity range. This contribution was incorporated into the Monte Carlo simulations as an additional Gaussian dispersion in \(\log L_{\mathrm{H}\alpha}\). The black-hole mass was subsequently calculated from the broad H$\alpha$ luminosity and FWHM as

\begin{multline}
M_{\rm BH} =
\left(3.0^{+0.6}_{-0.5}\right)\times10^{6}
\left(\frac{L_{\mathrm{H}\alpha}}
{10^{42}\ {\rm erg\ s^{-1}}}\right)^{0.45\pm0.03}
\\
{}\times
\left(\frac{{\rm FWHM}_{H\alpha}}
{1000\ {\rm km\ s^{-1}}}\right)^{2.06\pm0.06}
M_\odot .
\end{multline}

Absolute flux calibration was not performed for the FORS2 spectra. Therefore, the monochromatic continuum luminosities at 5100\,\AA\ were adopted from the SDSS NLSy1 catalogue of \citet{2017ApJS..229...39R}, using $\log(L_{5100}/{\rm erg\,s^{-1}})=43.89$ for FBQS~J1644+2619 and $\log(L_{5100}/{\rm erg\,s^{-1}})=43.55$ for TXS~2116$-$077.

Black-hole masses were calculated independently from the broad H$\alpha$ profiles observed in direct and polarized light, allowing a direct comparison between the two estimates.

For the total-flux spectra, the broad H$\alpha$ profile is detected with high signal-to-noise ratio. Consequently, the uncertainties in the fitted line parameters were estimated directly from the covariance matrix of the best-fitting model and propagated to the FWHM and black-hole mass estimates using standard error-propagation techniques.

\begin{figure*}[t]
\centering
\begin{subfigure}{}
    \centering
    \includegraphics[width=18truecm]{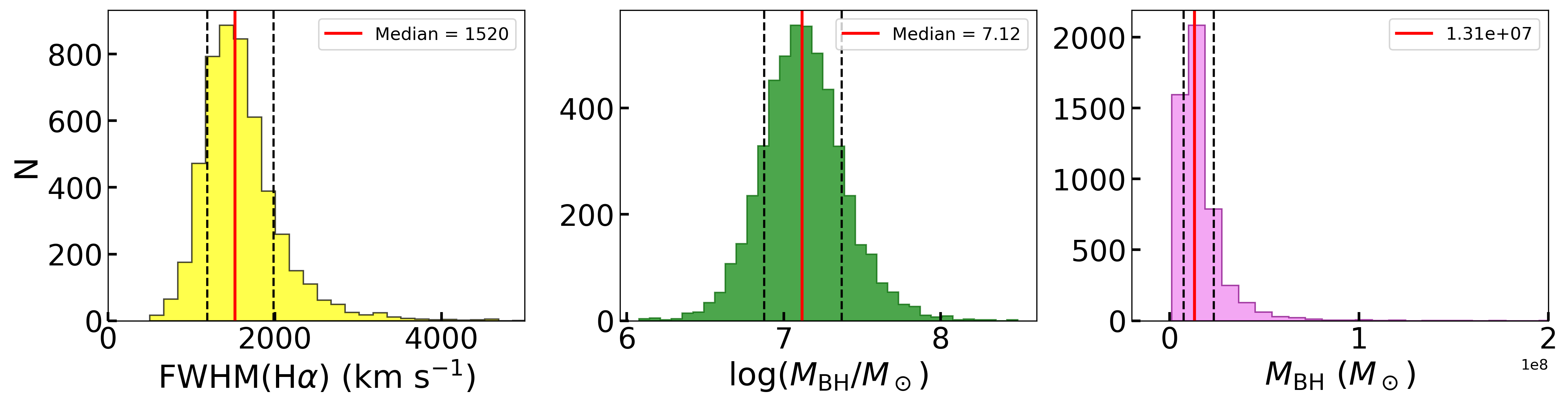}
\end{subfigure}

\vspace{0.4cm} 

\begin{subfigure}{}
    \centering
    \includegraphics[width=18truecm]{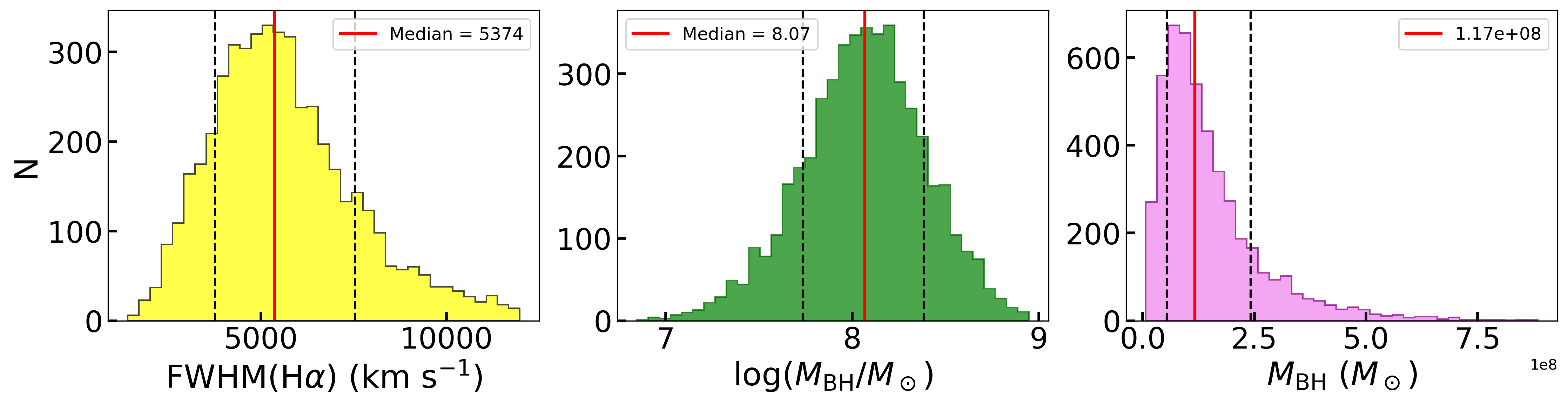}
\end{subfigure}
\caption{Monte Carlo probability distributions of the polarized H$\alpha$ FWHM velocity width (left panels), logarithm of the black-hole mass ($\log(M_{\rm BH}/M_\odot)$; middle panels), and absolute black-hole mass ($M_{\rm BH}$; right panels) for FBQS~J1644+2619 (top panels) and TXS~2116$-$077 (bottom panels), obtained from up to $N=5000$ Monte Carlo realizations. The solid red lines indicate the median values (50th percentile), while the vertical black dashed lines mark the 16th and 84th percentiles, corresponding to the asymmetric uncertainties.}
\label{fig:Monte_Carlo_all}
\end{figure*}

For the polarized-flux spectra, parameter uncertainties were estimated using Monte Carlo simulations. In each realization, the Stokes parameters were perturbed according to their measured uncertainties, a new polarized-flux spectrum was constructed, and the emission-line profile was refitted. The resulting distributions of the broad H$\alpha$ FWHM and black-hole mass were used to determine the median values together with the 16th and 84th percentile confidence intervals. The Monte Carlo distributions for both sources are presented in Figure~\ref{fig:Monte_Carlo_all}.

\subsection{Polarization structure across the broad H$\alpha$ line profile}

To examine the polarization properties across the broad H$\alpha$ emission line, the observed wavelength scale was converted into velocity space relative to the systemic redshift of each source ($z=0.145$ for FBQS~J1644+2619 and $z=0.260$ for TXS~2116$-$077). The line-of-sight velocity relative to the systemic H$\alpha$ wavelength was calculated using the classical Doppler relation,

\begin{equation}
v = c \left(
\frac{\lambda_{\rm obs}-\lambda_{H\alpha,\rm obs}}
{\lambda_{H\alpha,\rm obs}}
\right),
\end{equation}

where $c$ is the speed of light and $\lambda_{H\alpha,\rm obs}=\lambda_{H\alpha,\rm rest}(1+z)$ is the expected observer-frame wavelength of the H$\alpha$ line, adopting $\lambda_{H\alpha,\rm rest}=6562.8$\,\AA. This definition places the systemic H$\alpha$ wavelength at $v=0~{\rm km~s^{-1}}$ and provides a common reference for examining the polarization degree, polarization position angle, and corresponding $q$--$u$ behavior across the broad emission-line profile. Polarization properties across broad emission lines can provide insights into the geometry and kinematics of the broad-line region and the associated scattering medium (e.g., \citealt{2002MNRAS.335..773S,2005MNRAS.359..846S}). Figure~\ref{FBQS_TXS_PA_properties} shows the PA variation and corresponding $q$--$u$ distributions across the broad H$\alpha$ line for both sources. FBQS~J1644+2619 exhibits an apparent PA excursion of $\sim60^\circ$ relative to its continuum PA of $130^\circ$, while TXS~2116$-$077 shows a smaller variation of $\sim16^\circ$ relative to its continuum PA of $179.7^\circ$. Both sources also show structure in the $q$--$u$ plane within the line region.

\section{Results and discussion}\label{sec:results}

In this section, we discuss the spectropolarimetric results for the two $\gamma$-NLSy1 galaxies, FBQS~J1644+2619 and TXS~2116$-$077, focusing on the polarized broad H$\alpha$ emission, its line width relative to the total-flux profile, and the polarization properties across the emission line. These measurements provide complementary information on the BLR, its surrounding scattering environment, and the implications for black-hole mass estimates in $\gamma$-NLSy1 galaxies.

The broad H$\alpha$ emission line is significantly detected in polarized light in both FBQS~J1644+2619 and TXS~2116$-$077, with polarization degrees of $0.220\pm0.049\%$ and $0.365\pm0.090\%$, respectively. Previous broadband SED modeling suggests that the optical continuum in FBQS~J1644+2619 is predominantly thermal emission from the accretion disk, while the relativistic jet dominates its radio and high-energy emission \citep{2018MNRAS.476...43L,2019ApJ...872..169P}. Similarly, the optical continuum of TXS~2116$-$077 has been associated predominantly with thermal emission from the accretion disk \citep{2019ApJ...872..169P}. These results suggest that thermal emission from the accretion disk dominates the optical continuum in both sources. However, they do not necessarily constrain the origin of the polarized continuum during our observations, and a contribution from synchrotron emission cannot be excluded. 

The broad H$\alpha$ profile measured in total flux has a FWHM of $1423\pm33$ km\,s$^{-1}$ in FBQS~J1644+2619 and $2165\pm71$ km\,s$^{-1}$ in TXS~2116$-$077. The corresponding polarized broad-line widths are $1520^{+466}_{-329}$ km\,s$^{-1}$ and $5374^{+2163}_{-1607}$ km\,s$^{-1}$, respectively. Thus, the polarized and total-flux line widths are comparable in FBQS~J1644+2619, whereas TXS~2116$-$077 exhibits a substantially broader polarized H$\alpha$ profile, with a broadening ratio of approximately 2.5. The corresponding black-hole mass estimates obtained using the adopted virial calibration are $\log(M_{\rm BH}/M_\odot)=7.06^{+0.09}_{-0.10}$ and $7.12^{+0.25}_{-0.24}$ for the total and polarized flux in FBQS~J1644+2619, respectively, and $\log(M_{\rm BH}/M_\odot)=7.26^{+0.09}_{-0.09}$ and $8.07^{+0.32}_{-0.33}$ for TXS~2116$-$077.

The substantially broader polarized H$\alpha$ profile observed in TXS~2116$-$077 raises an important consideration regarding virial black-hole mass estimates. In this work, the total-flux and polarized spectra were analyzed using the same single-epoch virial calibration. However, the virial factor $f$ depends on the geometry and inclination of the BLR \citep[e.g.,][]{2006A&A...456...75C,2008RMxAC..32...86K,2023AandA...678A..63S}. If the scattered radiation samples the BLR from a different effective viewing angle, the appropriate virial factor may also differ. 
Consequently, the broader polarized line does not necessarily imply a larger intrinsic black-hole mass, but may instead reflect differences in the BLR kinematics as viewed through the scattering geometry. These polarized-line mass estimates should accordingly be interpreted as geometry-dependent estimates within the adopted virial framework, rather than as independent, orientation-corrected measurements \citep{2018A&A...614A.120S}.

\begin{figure*}
\begin{center}
\begin{subfigure}{}
    \includegraphics[width=8.15truecm,height=7.1truecm]{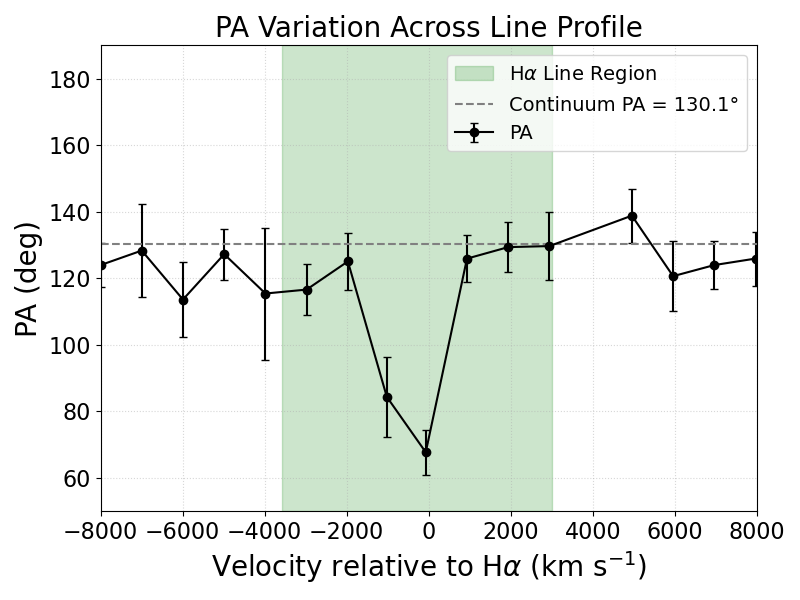}
    \includegraphics[width=8.25truecm,height=7.1truecm]{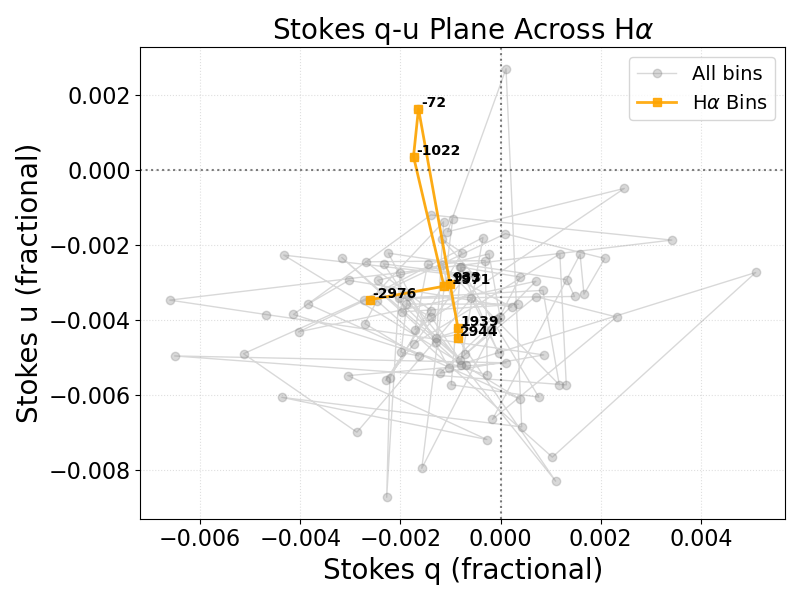}
\end{subfigure}
\begin{subfigure}{} \includegraphics[width=8.15truecm,height=6.8truecm]{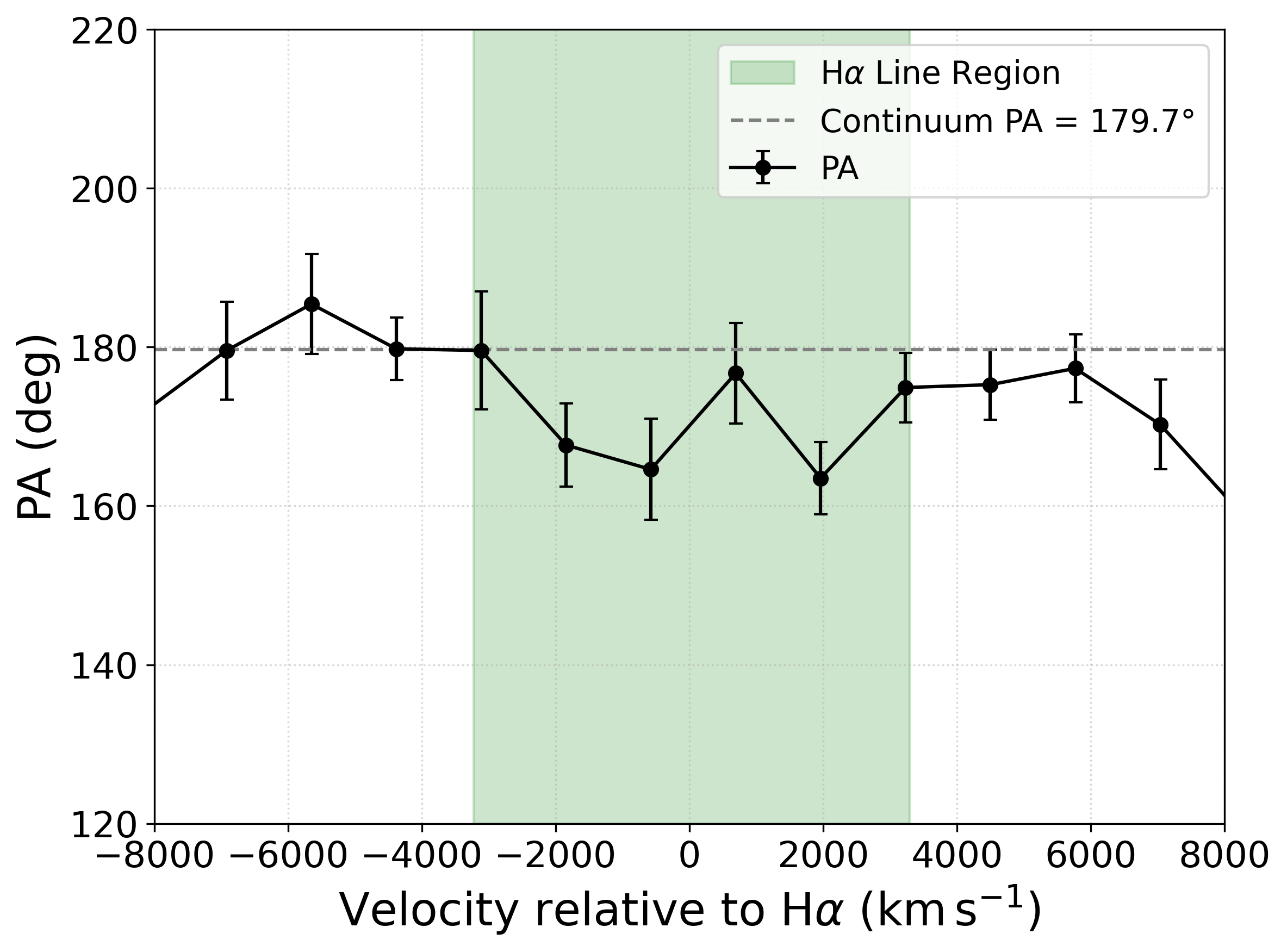}
    \includegraphics[width=8.35truecm,height=6.8truecm]{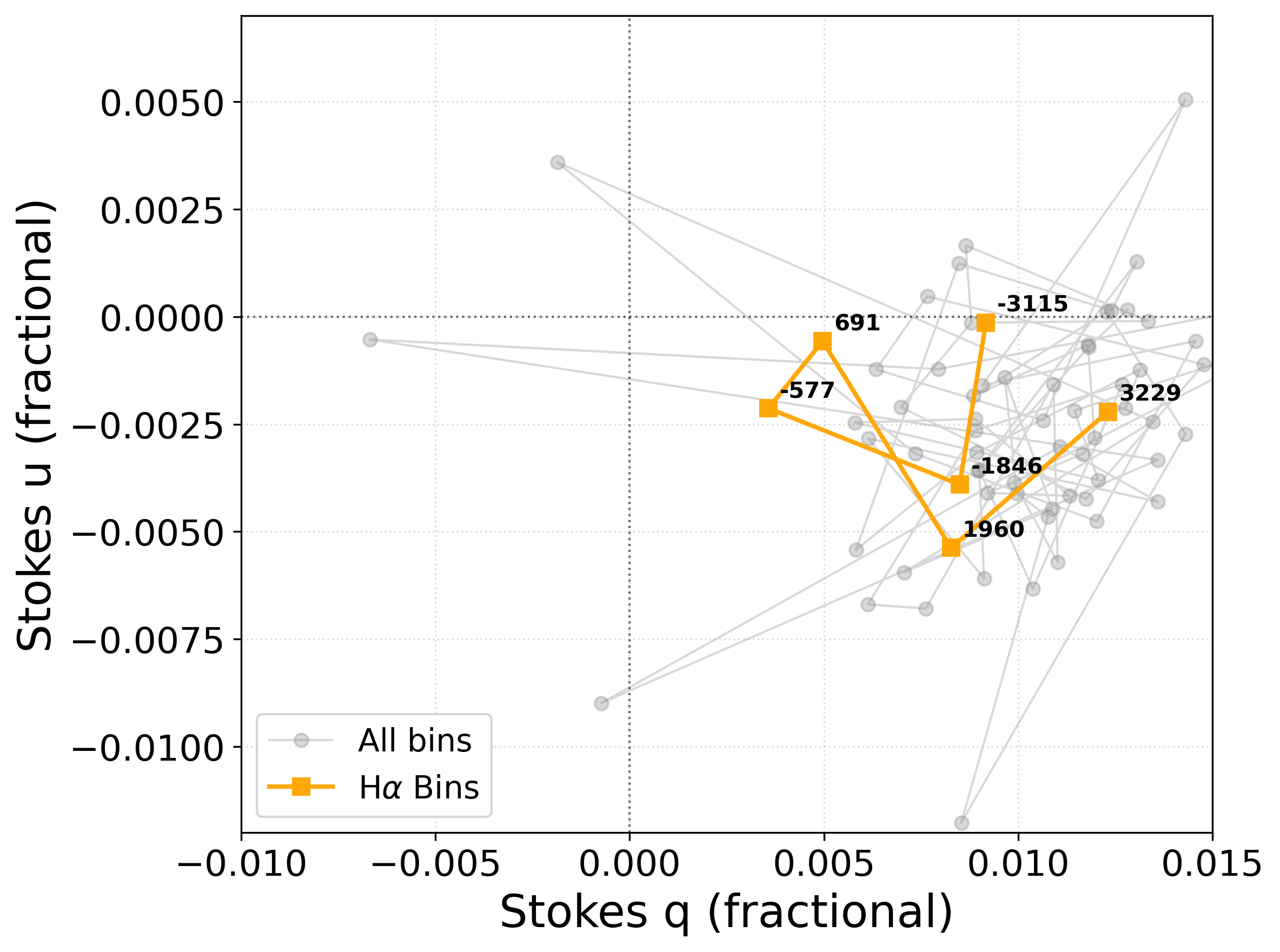}
\end{subfigure}
    \label{fig:PA_properties}
    \caption{Velocity-resolved polarization diagnostics across the broad H$\alpha$ line in FBQS~J1644+2619 (top) and TXS~2116$-$077 (bottom). \textit{Left:} Polarization position angle versus velocity relative to H$\alpha$; the shaded region marks the line-measurement window. \textit{Right:} $q$--$u$ diagram, with gray points showing all wavelength bins and orange points the H$\alpha$ line region. The labels indicate the velocity relative to H$\alpha$ (km s$^{-1}$).}
\label{FBQS_TXS_PA_properties}
\end{center}
\end{figure*}

The polarization properties across the broad H$\alpha$ profiles show apparent PA excursions of approximately $60^\circ$ in FBQS~J1644+2619 and approximately $16^\circ$ in TXS~2116$-$077, accompanied by structure in the $q$--$u$ plane in both sources (Figure \ref{FBQS_TXS_PA_properties}). Variations in polarization degree and PA across broad emission lines have been observed in Type~1 Seyfert galaxies and have been interpreted in terms of different scattering configurations, including equatorial and polar scattering \citep{2002MNRAS.335..773S,2004MNRAS.350..140S, 2005MNRAS.359..846S}. In particular, models involving a rotating line-emitting disk surrounded by an equatorial scattering region predict characteristic changes in polarization PA across broad emission lines \citep{2005MNRAS.359..846S}. The observed PA excursions and $q$--$u$ structures are qualitatively similar to these predicted polarization signatures. However, the statistical tests performed here do not establish significant wavelength-dependent variations in the normalized Stokes parameters. We therefore retain the observed PA excursions and $q$--$u$ structures as descriptive properties of the spectra, rather than using them as conclusive evidence for a specific scattering geometry. A more detailed characterization of the wavelength-dependent polarization structure, including possible curved trajectories in the $q$--$u$ plane, will require higher signal-to-noise observations and an appropriate statistical analysis.

The polarization properties of the two sources may also be affected by temporal variations and uncertainties in the polarized-line profiles. For FBQS~J1644+2619, the leave-one-OB-out analysis shows that the inferred polarized H$\alpha$ width remains broadly consistent with the combined-spectrum result when OB2--OB6 are excluded individually. However, excluding OB1 yields a FWHM of $4143^{+3019}_{-1689}$ km\,s$^{-1}$ and $\log(M_{\rm BH}/M_\odot)=8.02^{+0.50}_{-0.48}$. Although these estimates have higher central values, they remain consistent with the combined-spectrum results within approximately $2\sigma$, given their associated uncertainties. Differences in observing conditions between the OBs, particularly the better seeing during OB1, may have contributed to the sensitivity of the inferred line width to the inclusion of this OB. Moreover, temporal variations in polarization properties, as reported in radio-loud NLS1 galaxies \citep{2018A&A...618A..92A}, may lead to differences in the Stokes parameters between individual observations and consequently affect the shape of the combined polarized-line profile. We therefore interpret the polarized-line width and the corresponding black-hole mass estimate for FBQS~J1644+2619 with caution. In contrast, the polarization measurements of TXS~2116$-$077 are consistent with a common polarization vector across the observing campaign. Nevertheless, the inferred polarized-line width in this source is sensitive to the adopted profile modeling. These considerations should be taken into account when interpreting the polarized-line widths and their implications for the underlying BLR kinematics.

The optical classification of TXS~2116$-$077 has been a subject of debate in the literature. \citet{2020A&A...636L..12J} proposed an intermediate-type AGN classification based on their decomposition of the H$\beta$ emission line into two broad Gaussian components and a narrow Gaussian component. Their interpretation was primarily motivated by the significant contribution of the narrow component to the observed H$\beta$ profile and the presence of two distinct broad components. They reported FWHM values of approximately 4560 and 1860 km\,s$^{-1}$ for the two broad components and applied a similar decomposition to the H$\alpha$+[N\,II] blend. They also noted that TXS~2116$-$077 resides in a merging system, in which both the target and its companion galaxy host pseudo-bulges and exhibit late-type morphologies. In contrast, \citet{2023ApJ...943..136S} retained the NLSy1 classification, noting that the overall FWHM of the broad H$\beta$ component was not reported by \citet{2020A&A...636L..12J}.  In our total-flux spectrum, the broad H$\alpha$ component, modeled with a Lorentzian profile and a narrow Gaussian component, has an FWHM of $2165\pm71$ km\,s$^{-1}$. However, this H$\alpha$ measurement alone cannot establish the optical classification, which also depends on other spectral properties, including the broad H$\beta$ width, the [O\,III]/H$\beta$ flux ratio, and Fe~II strength. The different profile decompositions should also be considered when comparing the inferred broad-line widths and black-hole masses. As discussed in Subsection~\ref{profile_decom}, alternative two-Gaussian fits to our polarized H$\alpha$ profile yield somewhat larger FWHM values and, consequently, higher virial black-hole mass estimates than the single-Lorentzian fit adopted in our analysis.

The radio observations provide independent constraints on the orientation of TXS~2116$-$077. The VLBA images presented by \citet{2023ApJ...943..136S} reveal a parsec-scale core--jet structure with a jet PA of approximately $-170^\circ$, significant radio-core variability, and an apparent superluminal component moving at $\sim5.4c$. These properties indicate relativistic beaming, with a tentative jet viewing angle of $\sim9^\circ$. Under the equatorial-scattering interpretation, the scattering material views the BLR closer to its equatorial plane, enhancing the projected rotational velocity in the polarized spectrum. The polarized-to-total line-width ratio is therefore expected to increase towards smaller inclinations \citep{2005MNRAS.359..846S,2021MNRAS.502.5086C}. The ratio of the FWHM of the broad H$\alpha$ component in polarized and total flux, $W_{\rm pol}/W_{\rm tot}$, is $\sim2.5$. Under the simplified equatorial-scattering relation, $W_{\rm pol}/W_{\rm tot}\sim1/\sin i_{\rm BLR}$, this corresponds to an approximate BLR inclination of $i_{\rm BLR}\sim24^\circ$. Although model-dependent, this relatively small inclination is broadly consistent with the blazar-like orientation indicated by the radio observations, provided that the BLR and jet axes are approximately aligned.

The intermediate-type classification proposed by \citet{2020A&A...636L..12J} may indicate partial obscuration of the BLR in TXS~2116$-$077. Although the relatively small BLR inclination inferred above may be difficult to reconcile with obscuration by a torus aligned with the BLR and jet axes, the ongoing merger of TXS~2116$-$077 with a nearby Seyfert 2 companion galaxy, identified by \citet{2020ApJ...892..133P}, may provide an alternative source of obscuring material through the disturbed host-galaxy environment. Gas and dust associated with this environment could therefore contribute to the proposed partial obscuration of the BLR. However, the available observations do not allow us to establish the presence or geometry of such obscuration.

The optical polarization angles provide further insight into the scattering geometry. The continuum PA ($179.67^\circ\pm2.04^\circ$) is nearly parallel to the radio jet \citep{2023ApJ...943..136S}, with an offset of approximately $10^\circ$, whereas the H$\alpha$ PA ($154.74^\circ\pm6.89^\circ$) is offset by approximately $35^\circ$. The continuum alignment may reflect a contribution from jet-associated synchrotron emission. In the simplest axisymmetric scattering geometries, equatorial scattering produces polarization parallel to the projected radio axis, whereas polar scattering produces a perpendicular orientation \citep{2004MNRAS.350..140S,2005MNRAS.359..846S}. Although the polarized-to-total H$\alpha$ width ratio favors equatorial scattering, the H$\alpha$ PA does not follow the expected parallel or perpendicular alignment. This difference may point to a more complex scattering geometry or contributions from multiple polarization components.

Radio polarization measurements by \citet{2023ApJ...952...47T} add further context to the nuclear environment. They detected parsec-scale polarization at 22 GHz but no significant polarized flux at 43 GHz owing to instrumental limitations. Their reported large Faraday rotation measure and low core fractional polarization also point to a dense, magnetized nuclear environment. These results suggest that the nuclear structure may influence the observed polarization, although direct comparisons with the optical PAs should be made cautiously because the measurements probe different emission regions and propagation effects.

Previous polarimetric and spectropolarimetric studies of NLSy1 galaxies, including $\gamma$-ray-emitting sources, have explored their polarization properties, BLR geometry, orientation, and black-hole mass estimates (see Table~A.3). Among the $\gamma$-NLSy1 galaxies studied spectropolarimetrically, a range of polarized-line broadening has been reported. For 1H0323+342, \citet{2024MNRAS.532.3187J} reported a broadening ratio of 1.22, indicating that the polarized and total-flux H$\alpha$ widths are relatively similar. Their radiative-transfer modeling favors a low viewing angle of $9^\circ$--$24^\circ$ and a geometrically thick BLR, with the polarized emission predominantly arising from equatorial scattering. In contrast, PKS~2004$-$447 exhibits a polarized H$\alpha$ profile approximately six times broader than that observed in total flux, along with a PA rotation of $37^\circ\pm13^\circ$ across the line \citep{2016MNRAS.458L..69B}. These properties were interpreted in terms of equatorial scattering in a rotation-dominated BLR viewed at a small inclination. However, some limitations should be considered when comparing these results with those obtained from profile fitting.  In particular, the reported line-wing polarization ($\sim0.07\%$) is relatively low. Although the individual polarization measurements in the line wings have significances of approximately $3\sigma$, they differ from the continuum polarization by only about $1.2$--$1.3\sigma$, indicating that the wing polarization is not significantly different from the continuum level. Furthermore, the quoted polarized-line width of $\sim9000\ {\rm km\,s^{-1}}$ was inferred from the separation of the two polarization peaks, rather than obtained from direct profile fitting. Therefore, the broadening ratios derived in the two studies are not directly comparable, and these differences should be taken into account when interpreting the implications for the BLR scattering geometry.

The polarized-line broadening measured in our sources falls within the range reported for previously studied $\gamma$-NLSy1 galaxies. FBQS~J1644+2619 exhibits a broadening ratio of approximately 1.07, comparable to that reported for 1H0323+342, whereas TXS~2116$-$077 shows a larger ratio of approximately 2.5, although still below that reported for PKS~2004$-$447. For our sources, however, the statistical tests do not establish significant wavelength-dependent variations in the normalized Stokes parameters, limiting the constraints that can be placed on the scattering geometry. Taken together, our observations extend the existing sample by demonstrating that $\gamma$-NLSy1 galaxies exhibit a range of polarized-line broadening, from nearly comparable total and polarized widths to substantially broader polarized profiles. This diversity underscores the importance of combining polarized-line widths with statistically robust polarization signatures and detailed modeling to investigate the BLR kinematics and scattering environments of $\gamma$-NLSy1 galaxies.

\section{Conclusion}\label{sec:summary}

We have presented optical spectropolarimetric observations of the $\gamma$-NLSy1 galaxies FBQS~J1644+2619 and TXS~2116$-$077, detecting polarized broad H$\alpha$ emission in both sources. The polarized and total-flux line widths exhibit contrasting behavior: they are comparable in FBQS~J1644+2619, whereas the polarized H$\alpha$ profile in TXS~2116$-$077 is substantially broader, with a broadening ratio of approximately 2.5. These results demonstrate that polarized broad-line properties can differ considerably among $\gamma$-NLSy1 galaxies and provide complementary information on their BLR kinematics and scattering environments.

Further spectropolarimetric observations with higher signal-to-noise ratios and improved temporal coverage, together with a systematic comparison of the existing sample, will help constrain the diversity of BLR kinematics and scattering environments in these systems and clarify the implications of polarized broad-line measurements for black-hole mass estimates.

\begin{acknowledgements}
We are grateful to the anonymous referee for the helpful and constructive comments, which have contributed significantly to improving the manuscript. B.R. also sincerely thanks Dr. Luigi Foschini for his helpful suggestions and comments. B.R. gratefully acknowledges support from the ANID BASAL project FB210003 and FONDECYT Postdoctorado grant 3230631. W.M. acknowledges support from the ANID BASAL project FB210003. R.J.A. acknowledges support from FONDECYT grant 1231718 and the ANID BASAL project FB210003. This work is based on observations collected at the European Southern Observatory under ESO programs 113.26M4.001 and 113.26M4.002.     
\end{acknowledgements}

%
%

\bibliographystyle{aa} 
\bibliography{references}        

\clearpage
\begin{appendix}
\onecolumn
\section{Additional observational details and literature review}

\begin{table}[!ht]
\caption{Properties of the observed $\gamma$-NLSy1 galaxies and log of the FORS2 spectropolarimetric observations. Each observing block consists of four 660\,s exposures obtained at half-wave plate angles of $0^\circ$, $22.5^\circ$, $45^\circ$, and $67.5^\circ$. The listed airmass and seeing are the mean values over the four exposures. The slit position angle was $-10^\circ$ for all observing blocks, except for OB1 of FBQS~J1644+2619, which was obtained at $0^\circ$.}
\label{tab:obslog}
\centering
\small

\textbf{Source properties}

\medskip

\begin{tabular}{lcccccc}
\hline\hline
Source & Type & $z$ & R.A. (J2000) & Decl. (J2000) & $r_{\rm AB}$ & No. of OBs \\
\hline
FBQS~J1644+2619 & $\gamma$-NLSy1 & 0.145 &
16:44:42.54 &
+26:19:13.27 &
17.65 & 6 \\

TXS~2116$-$077 & $\gamma$-NLSy1 & 0.260 &
21:18:52.96 &
$-$07:32:27.60 &
17.80 & 9 \\
\hline
\end{tabular}

\vspace{0.5cm}

\textbf{Observation log}

\medskip

\begin{tabular}{lcccc}
\hline\hline
Source & OB & Date (UTC) & Mean airmass & Mean seeing ($''$)  \\
\hline

FBQS~J1644+2619 & OB1
& 2024-04-02 08:17:18.99 & 1.59 & 0.45 \\
& OB2 & 2024-04-18 08:00:33.33 & 1.63 & 0.78 \\
& OB3 & 2024-07-04 03:46:59.12 & 1.78 & 0.49 \\
& OB4 & 2024-08-07 01:20:47.15 & 1.69 & 0.70 \\
& OB5 & 2024-08-07 23:55:28.86 & 1.59 & 0.73 \\
& OB6 & 2024-08-08 00:51:26.83 & 1.65 & 0.75 \\

\hline

TXS~2116$-$077
& OB1 & 2024-07-30 06:49:00.07 & 1.16 & 0.62 \\
& OB2 & 2024-08-08 05:21:54.47 & 1.08 & 0.71  \\
& OB3 & 2024-08-08 02:55:19.55 & 1.14 & 0.70  \\
& OB4 & 2024-08-09 07:12:56.64 & 1.38 & 0.75 \\
& OB5 & 2024-08-10 05:12:23.96 & 1.07 & 0.76 \\
& OB6 & 2024-08-12 04:47:23.88 & 1.06 & 0.81 \\
& OB7 & 2024-08-12 05:54:22.84 & 1.15 & 0.72 \\
& OB8 & 2024-08-12 06:50:46.16 & 1.34 & 0.68 \\
& OB9 &2024-08-27 05:39:23.95 & 1.28 & 0.53 \\

\hline
\end{tabular}

\end{table}

\begin{table}[!ht]
\centering
\caption{FORS2 PMOS reduction settings and wavelength-calibration
statistics. The data were reduced with the \texttt{fors\_pmos\_science}
recipe using EsoRex 3.13.8.}
\label{tab:reduction}

\begin{tabular}{l c}
\hline
Parameter & Value \\
\hline
EsoRex version & 3.13.8 \\
Recipe & \texttt{fors\_pmos\_science} \\
Initial spectral dispersion & 1.4~\AA\,pixel$^{-1}$ \\
Rebin factor & 2 \\
Final spectral dispersion & 2.8~\AA\,pixel$^{-1}$ \\
Extraction radius & 6 pixels \\
Sky subtraction & Local sky (\texttt{skylocal = TRUE}) \\
Sky statistic & Mean (\texttt{skymedian = FALSE}) \\
Wavelength range & 6100--10300~\AA \\
Wavelength alignment & Median offset using reference sky lines \\
Sky-line reference & Internal reference-line list \\
Wavelength residuals & 0.289--0.509 pixel \\
Mean wavelength residual & 0.370 pixel ($\sim1.04$~\AA) \\
Polarization-beam extraction & Both beams at all four HWP positions \\
\hline
\end{tabular}
\end{table}

\begin{table}[!ht]
\centering
\caption{Previous polarimetric and spectropolarimetric studies of NLSy1 galaxies, with particular emphasis on $\gamma$-ray-emitting NLSy1s. Selected NLSy1 population studies relevant to BLR geometry, orientation, and black-hole mass estimates are also included.}
\label{tab:gamma-NLSy1_comparison}
\renewcommand{\arraystretch}{1.15}
\resizebox{\textwidth}{!}{%
\begin{tabular}{lccccc}
\hline
\textbf{Source / Study} &
\textbf{$z$} &
\textbf{$\gamma$-ray} &
\textbf{Data/wavelength coverage} &
\textbf{Study type} &
\textbf{Reference} \\
\hline

\multicolumn{6}{l}{\textit{Previous spectropolarimetric studies of NLSy1 galaxies}}\\
\hline

NLSy1 sample
& --
& No
& Optical spectropolarimetry
& Early NLSy1 spectropolarimetric study
& \citep{1989ApJ...342..224G} \\

IRAS 20181--2244
& 0.185
& No
& Optical spectropolarimetry
& Individual NLSy1 study
& \citep{1999ApJ...518..219K} \\

IRAS 13224--3809
& 0.066
& No
& Optical spectropolarimetry
& Individual NLSy1 study
& \citep{1999ApJ...518..219K} \\

NLSy1 sample
& --
& No
& Optical spectropolarimetry
& Seyfert 1 spectropolarimetric sample
& \citep{2002MNRAS.335..773S} \\

NLSy1 sample
& --
& No
& Optical spectropolarimetry
& Seyfert 1 polarization and orientation study
& \citep{2004MNRAS.350..140S} \\

25 low-$z$ Type 1 AGNs
& $<0.37$
& No
& VLT/FORS2 spectropolarimetry
& BLR geometry, inclination, and BH-mass bias
& \citep{2021MNRAS.502.5086C} \\

Mrk 1044
& 0.016
& No
& VLT/FORS2 spectropolarimetry
& High-accretion NLSy1
& \citep{2023AandA...678A..63S} \\

SDSS J080101.41+184840.7
& 0.192
& No
& VLT/FORS2 spectropolarimetry
& High-accretion NLSy1
& \citep{2023AandA...678A..63S} \\

IRAS 04416+1215
& 0.089
& No
& VLT/FORS2 spectropolarimetry
& High-accretion NLSy1
& \citep{2023AandA...678A..63S} \\

\hline
\multicolumn{6}{l}{\textit{Selected NLSy1 population studies}}\\
\hline

NLSy1 sample
& --
& --
& SDSS spectroscopy + X-ray
& NLSy1/BLSy1 comparison
& \citep{2022MNRAS.510.4379J} \\

NLSy1 sample
& $<0.8$
& --
& SDSS spectroscopy + optical variability
& NLSy1/BLSy1 comparison
& \citep{2026MNRAS.545f2138R}  \\

RL-NLSy1 sample
& --
& --
& Near-infrared imaging
& Host-galaxy study
& \citep{2020MNRAS.492.1450O} \\

NLSy1/RL-AGN sample
& --
& --
& Optical spectroscopy
& NLSy1/RL-AGN comparison
& \citep{2021Univ....7..484M} \\

\hline
\multicolumn{6}{l}{\textit{$\gamma$-ray-emitting NLSy1 galaxies}}\\
\hline

PMN J0948+0022
& 0.584
& Yes
& Optical polarimetry
& Individual $\gamma$-NLSy1 study
& \citep{2013ApJ...775L..26I} \\

PKS 2004--447
& 0.240
& Yes
& VLT/FORS2 spectropolarimetry
& BLR geometry and BH-mass study
& \citep{2016MNRAS.458L..69B} \\

1H 0323+342
& 0.062
& Yes
& MMT/SPOL spectropolarimetry
& BLR geometry and inclination
& \citep{2024MNRAS.532.3187J} \\

$\gamma$-NLSy1 population
& --
& Yes
& Radio, optical, X-ray, $\gamma$-ray
& Population study
& \citep{2019Galax...7...87D} \\

$\gamma$-NLSy1 sample
& --
& Yes
& SDSS, radio, X-ray, $\gamma$-ray
& Population study
& \citep{2018ApJ...853L...2P} \\

$\gamma$-NLSy1 sample
& --
& Yes
& Radio, optical, UV, X-ray, $\gamma$-ray
& Broadband population study
& \citep{2019ApJ...872..169P} \\

Six $\gamma$-NLSy1s
& --
& Yes
& Swift optical/UV + X-ray
& Variability study
& \citep{2020MNRAS.496.2213D, 2020MNRAS.498..859D} \\

\hline
\multicolumn{6}{l}{\textit{Sources studied in this work}}\\
\hline

FBQS J1644+2619
& 0.145
& Yes
& VLT/FORS2 spectropolarimetry
& BLR kinematics and BH-mass study
& This work \\

TXS~2116$-$077
& 0.260
& Yes
& VLT/FORS2 spectropolarimetry
& BLR kinematics and BH-mass study
& This work \\

\hline
\end{tabular}%
}
\end{table}
\end{appendix}
\end{document}